\documentclass[12pt]{article}

\usepackage{amsmath,graphicx}
\usepackage[table]{xcolor}
\usepackage{fullpage}
\usepackage{setspace}
\usepackage{amsfonts}
\usepackage{lineno}
\usepackage{pdflscape}
\usepackage{hyperref}
\usepackage{authblk}
\usepackage{microtype}
\usepackage[table]{xcolor}
\usepackage[
  backend=biber,
  bibstyle=vancouver,
  citestyle=numeric-comp,
  sorting=none,
  sortcites=true,
  doi=true,
  url=true,
  natbib=true
]{biblatex}
\renewcommand{\arraystretch}{2.0}

\title{\sc{Quantifying parameter and predictive uncertainty with generalised profiling}}

\author[1,2]{Matthew J. Simpson}
\author[1,2]{Eamon Conway}
\affil[1]{School of Mathematical Sciences, Queensland University of Technology (QUT), Brisbane, Australia.}
\affil[2]{ARC Centre of Excellence for the Mathematical Analysis of Cellular Systems, QUT, Brisbane,  Australia.}

\date{}

\begin{document}


\maketitle

\begin{abstract}
Generalised profiling efficiently estimates parameters in differential equation models without the need for repeated numerical simulation; however, uncertainty quantification for parameter estimates and model predictions is less developed. We introduce a simulation-based workflow that treats the complete generalised profiling procedure as a computational estimator, and we use parametric bootstrap simulation to quantify finite-sample parameter uncertainty, construct joint confidence regions, and explore practical parameter identifiability.  Using simulation experiments, we assess the frequentist coverage and calibration of these confidence regions, and propagate parameter uncertainty through the differential equation models to construct confidence intervals for deterministic trajectories and prediction intervals for future stochastic observations.  We demonstrate the framework for ordinary and partial differential equation models paired with Gaussian and non-Gaussian observations, and our simulation experiments include both well- and poorly identified settings. Overall, our results show that simulation-based uncertainty quantification extends generalised profiling beyond efficient parameter estimation to provide a computational framework for assessing practical parameter identifiability, quantifying uncertainty, and making model-based predictions across a range of process and observation models.
\end{abstract}

\newpage 
\section{Introduction}\label{sec:Introduction}
Parameter estimation for differential equation (DE) models is a central problem in mathematical modelling with broad applications in chemistry, biology, physics, earth sciences, and economics. Conventional likelihood-based approaches~\cite{Pawitan2001, Wasserman2004} can be computationally demanding because they require repeated numerical simulations of the governing DE models across the parameter space~\cite{Dattner2018,Hines2014,Wu2026,Simpson2020}. Generalised profiling is an attractive alternative because it approximates the DE solution using basis functions and estimates model parameters without repeatedly solving the underlying DE~\cite{Ramsay2007,Ramsay2017,Simpson2026GP}. Despite these computational advantages, applications of generalised profiling remain relatively specialised~\cite{Cao2008,Hooker2011}. A key challenge is that practical parameter identifiability analysis and the propagation of parameter uncertainty into model predictions are less routinely addressed within the generalised profiling framework~\cite{Kreutz2012,Raue2009,Wieland2021,Cogan2026,Colebank2025}. Since parameter estimates alone do not reveal how strongly the data constrain the model parameters or how estimation uncertainty affects predictions, a more complete framework for uncertainty quantification in generalised profiling is of interest.

Generalised profiling was introduced by Ramsay and coworkers~\cite{Ramsay2007} as a framework for parameter estimation in DE models, and subsequent work has further developed various theoretical properties and demonstrated the application of generalised profiling to a range of ODE models~\cite{Cao2008,Hooker2011,Ramsay2017,Simpson2026GP}. The original formulation also considered parameter uncertainty using local derivative-based approximations to characterise the sampling variability of estimated parameters, with a strong focus on classical additive Gaussian observation models~\cite{Ramsay2007,Ramsay2017}. These derivative-based methods characterise sampling variability using the local covariance structure obtained by linearising the estimator around the best-fit solution. This provides a useful and computationally efficient measure of uncertainty when the sampling distribution is well described by local behaviour. However, local covariance approximations may fail to capture finite-sample effects, such as estimator bias and asymmetry in sampling distributions, as well as the effects of parameter constraints. Furthermore, these approximate approaches do not establish whether nominal confidence regions achieve the intended frequentist coverage. More generally, previous uncertainty-quantification developments for generalised profiling have not focused on non-Gaussian observation processes such as multinomial or Poisson count data~\cite{Simpson2024,Simpson2026}. A complementary computational approach is required to characterise the sampling distribution directly by repeatedly generating data from the specified observation model and reapplying the complete estimation procedure. This avoids representing parameter uncertainty solely through a local approximation and provides a direct path to finite-sample confidence regions, coverage assessment, and predictive uncertainty for both Gaussian and non-Gaussian observation models.

In this work we develop a simulation-based framework for uncertainty quantification in generalised profiling by treating the complete profiling procedure as a computational operator, $\widehat{\boldsymbol{\theta}}=\mathcal{A}(\mathbf{y})$, where $\widehat{\boldsymbol{\theta}}$ denotes the joint parameter estimate, $\mathbf{y}$ is the observed data, and $\mathcal{A}(\cdot)$ represents the generalised profiling procedure~\cite{Sharp2021}.  Our aim is to characterise the finite-sample behaviour of this estimator through repeated simulation. Bootstrap data sets are generated from the calibrated DE model and observation process, and the complete generalised profiling procedure is reapplied to each simulated data set. The resulting bootstrap distribution is used to construct reflected parameter samples and joint confidence regions, which provide information about the practical identifiability of those parameter estimates.  Further simulation experiments are used to assess the frequentist coverage and calibration of the parameter confidence sets. Parameter uncertainty is propagated through the DE model to construct pointwise confidence intervals for deterministic trajectories and prediction intervals for future observations. As we demonstrate, this computational workflow accommodates non-Gaussian observation processes and parameter constraints because each simulated data set is generated from the specified observation model and analysed using the same complete estimation procedure.

We illustrate the estimation, identifiability, and prediction workflow using a range of DE-based process models, including both ordinary differential equation (ODE) and partial differential equation (PDE) models.  Different observation models are
considered, including additive Gaussian, multinomial, and Poisson observations, with the latter two approaches being naturally suited to non-negative integer count data~\cite{Simpson2024,Simpson2026}. Example computations are motivated by: (i) biological applications using the scalar logistic growth ODE model describing population growth; (ii) applications in chemistry using a system of ODEs arising from mass-action kinetics to describe the dynamics of a chemical reaction network; and, (iii) a physical application involving a PDE-based model of spatio-temporal transport relevant to applications in fluid mechanics, geology and stochastic random walk phenomena. Open-source Julia code is provided on \href{https://github.com/ProfMJSimpson/PL_Bootstrap}{GitHub} so that all calculations can be reproduced and extended as required.

\section{Methods}\label{sec:methods}\label{sec:GP}

We first introduce the notation and computational framework for
generalised profiling, focusing on systems of ODEs before extending
the approach to PDE models. Additional details required for PDE
calculations are provided separately in Conway and Simpson~\cite{ConwaySimpson2026}.

\subsection{Differential equation and observation models}
\label{sec:GPmodel}

Consider a system of $I\in\mathbb{Z}_{>0}$ ODEs,
\begin{equation}
\frac{\mathrm{d}\mathbf{u}(t)}{\mathrm{d}t} =
\mathbf{f}\left(\mathbf{u}(t),\boldsymbol{\theta}\right),
\qquad \mathbf{u}(0)=\mathbf{u}_0,
\label{eq:generalODE}
\end{equation}
where $\mathbf{u}(t)=(u_1(t),\ldots,u_I(t))^{\mathsf T}$
is the vector of dependent variables and
$\boldsymbol{\theta}=(\theta_1,\ldots,\theta_P)^{\mathsf T}$
is the vector of $P\in\mathbb{Z}_{>0}$ unknown model parameters.
For a scalar ODE with $I=1$ we write $u(t)$.

We distinguish between the deterministic model solution and random
observations by letting $\mathbf{Y}_k$ denote the random observation
at time $t_k$ and $\mathbf{y}_k$ denote the observed realisation.
The observation model is written generically as
\begin{equation}
\mathbf{Y}_k \sim
\mathcal{F}\left(\mathbf{u}(t_k;\boldsymbol{\theta}),
\boldsymbol{\phi}\right),
\qquad k=1,\ldots,K,
\label{eq:generalObservation}
\end{equation}
where $K$ is the number of observations, $\mathcal{F}$ represents
the assumed observation distribution and $\boldsymbol{\phi}$
contains any additional parameters in the observation model.
The stacked observation vector is denoted by
$\mathbf{y}=(\mathbf{y}_1^{\mathsf T},\ldots,
\mathbf{y}_K^{\mathsf T})^{\mathsf T}$.
For example, $\mathcal{F}$ may correspond to an additive Gaussian
observation model with standard deviation $\sigma$, or to a
discrete count distribution such as a Poisson or multinomial
distribution~\cite{Simpson2024,Simpson2026}.
In the ODE and PDE examples considered here, observations at
distinct times and space--time locations, respectively, are assumed
to be independent. Additional parameters $\boldsymbol{\phi}$ in
the observation model are assumed known.

\subsection{B-spline representation}
\label{sec:GPspline}

Generalised profiling approximates the dependent variables (or suitable transformations of those variables) using basis
expansions. For ODE models we write
\begin{equation}
\widetilde{u}_i(t;\mathbf{c}_i) =
\sum_{j=1}^{J}c_{ij}B_j(t),
\qquad i=1,\ldots,I,
\label{eq:splineExpansion}
\end{equation}
where $B_j(t)$ are spline basis functions,
$J\in\mathbb{Z}_{>0}$ is the number of basis functions, and
$\mathbf{c}_i=(c_{i1},\ldots,c_{iJ})^{\mathsf T}$ is the
corresponding vector of spline coefficients.
Together, we write
$\widetilde{\mathbf{u}}(t;\mathbf{c}) =
(\widetilde{u}_1(t;\mathbf{c}_1),\ldots,
\widetilde{u}_I(t;\mathbf{c}_I))^{\mathsf T}$,
where
$\mathbf{c}=(\mathbf{c}_1^{\mathsf T},\ldots,
\mathbf{c}_I^{\mathsf T})^{\mathsf T}\in\mathbb{R}^{IJ}$
is the stacked vector of spline coefficients.
Throughout this work, $\mathbf{u}(t;\boldsymbol{\theta})$
denotes the solution of the DE model and
$\widetilde{\mathbf{u}}(t;\mathbf{c})$ denotes the corresponding
approximation obtained from the spline representation.

When the dependent variables satisfy conservation relationships,
the number of independently represented spline functions can be
reduced by incorporating these relationships directly into the
approximation. Alternatively, when the dependent variables are
subject to positivity constraints, it can be convenient to construct
spline approximations of logarithmically transformed dependent
variables and formulate the corresponding transformed DE model.
In each case, $\mathbf{c}$ denotes the vector of freely estimated
spline coefficients.  We will illustrate both possibilities in Section \ref{sec:R&D}.

Since the spline basis is known, each spline expansion and its
derivatives are linear in the corresponding spline coefficients.
For a scalar problem with a direct spline representation, for example,
\begin{equation}
\widetilde{u}(t;\mathbf{c}) = \mathbf{B}(t)\mathbf{c},
\qquad
\frac{\mathrm{d}\widetilde{u}(t;\mathbf{c})}{\mathrm{d}t}
= \mathbf{B}'(t)\mathbf{c},
\label{eq:splineMatrix}
\end{equation}
where $\mathbf{B}(t)=(B_1(t),\ldots,B_J(t))
\in\mathbb{R}^{1\times J}$ is a row vector of spline basis
functions.
Evaluating the basis functions at the observation times gives
the design matrix $\mathbf{B}_{\mathrm{d}}\in\mathbb{R}^{K\times J}$,
with entries $(\mathbf{B}_{\mathrm{d}})_{kj}=B_j(t_k)$.
Similar design matrices for the basis functions and their
derivatives can be constructed.  These design matrices are independent of the spline coefficients and
DE parameters and remain fixed throughout generalised profiling.

For the ODE problems, we use cubic B-splines constructed from
the observation times following Simpson et al.~\cite{Simpson2026GP},
with $J=K$ unless otherwise stated.
For the parabolic PDE example in Section~\ref{sec:ADE} we use a tensor-product basis
with quartic B-splines in space and cubic B-splines in time,
reflecting the second-order spatial and first-order temporal
derivatives appearing in the PDE.
All B-spline bases are constructed and evaluated using the
open-source Julia package
\texttt{BSplineKit.jl}~\cite{deBoor2001,Polanco2025}.

Initial spline coefficients are obtained by interpolation or
penalised fitting of the observations, with the particular
initialisation procedure depending on the observation model
and any constraints on the dependent variables.
The prescribed initial conditions in Equation~\eqref{eq:generalODE}
are imposed when solving the original DE model, but are not
imposed as exact equality constraints on the spline approximations
in the examples considered here.

\subsection{Generalised profiling}
\label{sec:GPcriterion}

Generalised profiling balances agreement with the observation
data and the DE model.
We denote the data discrepancy by
$\mathcal{D}_{\mathrm{data}}(\mathbf{y},\mathbf{c})$,
whose particular form depends on the observation model.
For independent additive Gaussian observations with known
variance $\sigma^2$ and independent observation errors for
each dependent variable, we use the negative log-likelihood
up to an additive constant,
\begin{equation}
\mathcal{D}_{\mathrm{data}}(\mathbf{y},\mathbf{c})
= \frac{1}{2\sigma^2}
\sum_{k=1}^{K}
\left\|\mathbf{y}_k-\widetilde{\mathbf{u}}(t_k;\mathbf{c})
\right\|_2^2.
\label{eq:GaussianDiscrepancy}
\end{equation}
For non-Gaussian observations, we use likelihood-based
discrepancies~\cite{NelderWedderburn1972}, as described below in
Section~\ref{sec:GPIRLS}.

For ODE models, agreement with the DE model over the time interval
$[0,T]$ is quantified by the time-averaged squared residual,
\begin{equation}
\mathcal{D}_{\mathrm{DE}}(\boldsymbol{\theta},\mathbf{c})
= \frac{1}{T}\int_0^T
\left\|
\frac{\mathrm{d}\widetilde{\mathbf{u}}(t;\mathbf{c})}{\mathrm{d}t}
-\mathbf{f}\left(\widetilde{\mathbf{u}}(t;\mathbf{c}),
\boldsymbol{\theta}\right)
\right\|_2^2\,\mathrm{d}t,
\label{eq:DEdiscrepancyIntegral}
\end{equation}
which, on a fine, uniformly spaced temporal grid
$t_1^f,\ldots,t_L^f$ consisting of $L$ points, is approximated by
\begin{equation}
\mathcal{D}_{\mathrm{DE}}(\boldsymbol{\theta},\mathbf{c})
\approx \frac{1}{L}\sum_{\ell=1}^{L}
\left\|
\frac{\mathrm{d}\widetilde{\mathbf{u}}(t_\ell^f;\mathbf{c})}
{\mathrm{d}t}
-\mathbf{f}\left(\widetilde{\mathbf{u}}(t_\ell^f;\mathbf{c}),
\boldsymbol{\theta}\right)
\right\|_2^2.
\label{eq:DEdiscrepancy}
\end{equation}
This formulation extends naturally to PDE models by integrating
the squared PDE residual over multiple independent variables
and evaluating the resulting integral using numerical
quadrature~\cite{ConwaySimpson2026}.  When transformed dependent variables are represented using
splines, the DE discrepancy can be formulated in terms of
the corresponding transformed DE model.

We consider a generalised profiling criterion of the form
\begin{equation}
\mathcal{Q}(\boldsymbol{\theta},\mathbf{c}) =
w_{\mathrm{d}}\mathcal{D}_{\mathrm{data}}(\mathbf{y},\mathbf{c})
+w_{\mathrm{m}}\mathcal{D}_{\mathrm{DE}}
(\boldsymbol{\theta},\mathbf{c}),
\label{eq:GPobjective}
\end{equation}
where $w_{\mathrm{d}}>0$ and $w_{\mathrm{m}}>0$ control the
relative contributions of the observation data and the DE model,
respectively.  In our implementations, these weights are updated during
generalised profiling using inverse-discrepancy
measures~\cite{Simpson2026GP} as follows.
Let $\mathcal{S}_{\mathrm{d}}$ and $\mathcal{S}_{\mathrm{m}}$
denote non-negative measures of agreement with the observation
data and DE model, respectively.
The weights are updated according to $w_{\mathrm{d}} =1 / \max\{\mathcal{S}_{\mathrm{d}},
\epsilon_{\mathrm{d}}\}$ and $w_{\mathrm{m}}
=1 /\max\{\mathcal{S}_{\mathrm{m}},
\epsilon_{\mathrm{m}}\}$, where $\epsilon_{\mathrm{d}}>0$ and $\epsilon_{\mathrm{m}}>0$
are prescribed lower bounds that prevent the weights from
becoming unbounded.  Typically, $\mathcal{S}_{\mathrm{d}}=\mathcal{D}_{\mathrm{data}}$
and $\mathcal{S}_{\mathrm{m}}=\mathcal{D}_{\mathrm{DE}}$,
although alternative scaling conventions can be used when
constructing the optimisation criterion and updating its weights.
In particular, additive constants and multiplicative scaling
factors in likelihood-derived discrepancies can influence the
relative contributions of the data and DE terms when the
weights are updated adaptively.

\subsection{Parameter and spline coefficient estimation}
\label{sec:GPoptimisation}
\label{sec:GPleastsquares}

Generalised profiling alternates between updating the DE parameters,
the spline coefficients and the discrepancy weights, with $r$
denoting the generalised profiling iteration index.
The particular initialisation and ordering of these updates
can depend on the DE model and observation process.  For fixed spline coefficients $\mathbf{c}^{(r)}$ and positive
discrepancy weights, the parameter update is based on the
minimisation problem
\begin{equation}
\boldsymbol{\theta}^{(r+1)}
= \arg\min_{\boldsymbol{\theta}}
\mathcal{Q}(\boldsymbol{\theta},\mathbf{c}^{(r)})
= \arg\min_{\boldsymbol{\theta}}
\mathcal{D}_{\mathrm{DE}}(\boldsymbol{\theta},\mathbf{c}^{(r)}).
\label{eq:parameterUpdate}
\end{equation}
The second equality follows because the data discrepancy is
independent of $\boldsymbol{\theta}$ for fixed spline coefficients.

When the DE residual is linear in the unknown model
parameters, the parameter update reduces to a linear least-squares
problem, which can be solved directly when the resulting parameter
values are admissible.  Throughout this work, we use the term linear to include affine dependence, since both cases give rise to linear least-squares problems.  Whenever numerical optimisation is required, we use the
Nelder--Mead algorithm implemented in \texttt{NLopt}, with simple
bound constraints~\cite{Johnson2024,Nocedal}.
Parameter transformations can also be used to accommodate
constraints on the DE parameters.
Importantly, evaluating the DE discrepancy using the current
spline approximation avoids repeatedly solving the DE model.

For fixed DE parameters and discrepancy weights, the spline
coefficients are updated using least-squares formulations
of the combined data and DE discrepancies.
When both discrepancies are quadratic in the spline coefficients,
their numerical representations can be written, up to additive
constants independent of $\mathbf{c}$, as
\begin{equation}
\mathcal{D}_{\mathrm{data}} =
\left\|\mathbf{A}_{\mathrm{d}}\mathbf{c}
-\mathbf{b}_{\mathrm{d}}\right\|_2^2,
\qquad
\mathcal{D}_{\mathrm{DE}} =
\left\|\mathbf{A}_{\mathrm{m}}\mathbf{c}
-\mathbf{b}_{\mathrm{m}}\right\|_2^2.
\end{equation}
The matrices $\mathbf{A}_d$ and $\mathbf{A}_m$ are constructed
from the spline design matrices introduced previously in Section~\ref{sec:GPspline},
while the vectors $\mathbf{b}_d$ and $\mathbf{b}_m$ contain
terms that are independent of the spline coefficients.  Any normalisation factors and numerical quadrature weights
are incorporated into the matrices and response vectors.
For example, the factor $1/L$ in Equation~\eqref{eq:DEdiscrepancy}
gives rise to a corresponding factor $1/\sqrt{L}$ in
$\mathbf{A}_{\mathrm{m}}$ and $\mathbf{b}_{\mathrm{m}}$.
Minimising Equation~\eqref{eq:GPobjective} with respect to the
spline coefficients, in the absence of additional constraints,
is therefore equivalent to solving the stacked least-squares
problem
\begin{equation}
\min_{\mathbf{c}}
\left\|
\begin{bmatrix}
\sqrt{w_{\mathrm{d}}}\mathbf{A}_{\mathrm{d}}
\\[2mm]
\sqrt{w_{\mathrm{m}}}\mathbf{A}_{\mathrm{m}}
\end{bmatrix}
\mathbf{c}
-
\begin{bmatrix}
\sqrt{w_{\mathrm{d}}}\mathbf{b}_{\mathrm{d}}
\\[2mm]
\sqrt{w_{\mathrm{m}}}\mathbf{b}_{\mathrm{m}}
\end{bmatrix}
\right\|_2^2.
\label{eq:stackedLS}
\end{equation}
A single linear least-squares solve is sufficient when the
data discrepancy is quadratic and the DE residual is linear
in the spline coefficients for fixed
$\boldsymbol{\theta}$, as occurs for linear DE models with
additive Gaussian observations~\cite{Simpson2026GP}.
The following subsections extend this formulation to nonlinear
DE models and non-Gaussian observations.

\subsection{Nonlinear differential equations}
\label{sec:GPnonlinear}

For nonlinear DE models,
the DE discrepancy is generally non-quadratic in the spline
coefficients.
A straightforward approach to accommodate this is to use fixed-point or Picard-type
approximations~\cite{Kelley1995,Simpson2026GP}.
This involves evaluating the nonlinear right-hand side 
using the current spline approximation
$\widetilde{\mathbf{u}}^{(r)}(t)
=\widetilde{\mathbf{u}}(t;\mathbf{c}^{(r)})$
and fixed DE parameters,
\begin{equation}
\mathbf{f}^{(r)}(t_\ell^f)
=\mathbf{f}\left(\widetilde{\mathbf{u}}^{(r)}(t_\ell^f),
\boldsymbol{\theta}\right),
\qquad \ell=1,\ldots,L,
\label{eq:frozenRHS}
\end{equation}
and hold these values fixed during the next spline update.
This gives a quadratic surrogate for the DE discrepancy,
\begin{equation}
\mathcal{D}_{\mathrm{DE}}(\boldsymbol{\theta},\mathbf{c})
\approx \frac{1}{L}\sum_{\ell=1}^{L}
\left\|
\frac{\mathrm{d}\widetilde{\mathbf{u}}(t_\ell^f;\mathbf{c})}
{\mathrm{d}t}
-\mathbf{f}^{(r)}(t_\ell^f)
\right\|_2^2.
\label{eq:frozenRHSobjective}
\end{equation}
Combining this surrogate with the Gaussian data discrepancy
again gives a linear least-squares problem of the form
\eqref{eq:stackedLS}.
The nonlinear right-hand side is re-evaluated using the
updated spline approximation in subsequent iterations.

In particular applications it is not necessary to hold the entire
right-hand side fixed. Selected nonlinear factors can instead be evaluated using
the current spline approximation, provided that the resulting DE residual is linear or affine in the new spline coefficients.
For example, a squared derivative appearing in a nonlinear PDE can be approximated by the product of the derivative of
the current spline approximation and the corresponding derivative of the new spline approximation.
The resulting quadratic surrogate can then be incorporated into Equation~\eqref{eq:stackedLS} which can be solved very efficiently using standard computational linear algebra tools.

\subsection{Non-Gaussian observations}
\label{sec:GPIRLS}

For non-Gaussian observations, the data discrepancy is generally
not quadratic in the spline coefficients.
We accommodate this using iteratively reweighted least squares
(IRLS), which is a standard approach for calibrating generalised linear models
and penalised likelihood models~\cite{NelderWedderburn1972,
McCullaghNelder1989,Green1984,Wood2017}.   The fundamental idea is to replace the non-quadratic data discrepancy with
a local quadratic approximation, allowing the spline coefficients
to be updated using successive linear least-squares problems.

We consider likelihood-derived data discrepancies of the form
\begin{equation}
\mathcal{D}_{\mathrm{data}}(\mathbf{y},\mathbf{c})
=2\gamma
\left\{\ell_{\mathrm{ref}}(\mathbf{y})
-\ell(\mathbf{y};\mathbf{c})\right\},
\label{eq:deviance}
\end{equation}
where $\ell(\mathbf{y};\mathbf{c})$ is the observation
log-likelihood evaluated using the spline approximation,
$\gamma>0$ is a scaling factor, and
$\ell_{\mathrm{ref}}(\mathbf{y})$ is a reference value that
is independent of the spline coefficients.
For example, taking
$\ell_{\mathrm{ref}}(\mathbf{y})=\ell_{\mathrm{sat}}(\mathbf{y})$,
where $\ell_{\mathrm{sat}}(\mathbf{y})$ is the maximised
log-likelihood of a saturated model, and
$\gamma=1/K$ gives the deviance normalised
by the number of observations~\cite{NelderWedderburn1972}.
Alternatively, taking $\ell_{\mathrm{ref}}(\mathbf{y})=0$
gives a scaled negative log-likelihood.

We use the Fisher-scoring formulation of IRLS, in which the
observed negative Hessian of the log-likelihood is replaced
by the Fisher information matrix~\cite{Green1984,McCullaghNelder1989}.
At IRLS iteration $s$, let $\boldsymbol{\eta}^{(s)}$ denote the
fitted quantities with respect to which the observation
log-likelihood is locally approximated.
Depending on the observation model, these quantities may represent individual dependent variables or transformations of them, evaluated at the observation locations.
The score vector and Fisher information matrix are
\begin{equation}
\mathbf{g}^{(s)}
=\left.\frac{\partial\ell}{\partial\boldsymbol{\eta}}
\right|_{\boldsymbol{\eta}=\boldsymbol{\eta}^{(s)}},
\qquad
\mathbf{W}^{(s)}
=-\mathbb{E}\left[
\left.
\frac{\partial^2\ell}
{\partial\boldsymbol{\eta}\,
\partial\boldsymbol{\eta}^{\mathsf T}}
\right|_{\boldsymbol{\eta}=\boldsymbol{\eta}^{(s)}}
\right],
\end{equation}
where the expectation is taken with respect to the observation
model evaluated at the current spline approximation.
Assuming that $\mathbf{W}^{(s)}$ is positive definite, as is the case for many standard observation models,
the working response is
\begin{equation}
\mathbf{z}^{(s)}
=\boldsymbol{\eta}^{(s)}
+\left(\mathbf{W}^{(s)}\right)^{-1}\mathbf{g}^{(s)},
\label{eq:IRLSworkingresponse}
\end{equation}
which replaces the original observations in
the local weighted least-squares problem.

For the non-Gaussian examples we consider, the fitted
quantities are linear in the spline coefficients, so we write
$\boldsymbol{\eta}=\mathbf{G}\mathbf{c}$, where $\mathbf{G}$
is the corresponding design matrix.
For example, for a scalar ODE problem where the fitted
quantity is represented directly using a spline expansion,
$\mathbf{G}=\mathbf{B}_{\mathrm{d}}$.
Using the working response and Fisher information matrix,
the likelihood-derived discrepancy in
Equation~\eqref{eq:deviance} is approximated locally by
\begin{equation}
\mathcal{D}_{\mathrm{data}}(\mathbf{y},\mathbf{c})
\approx \gamma
\left(\mathbf{G}\mathbf{c}-\mathbf{z}^{(s)}\right)^{\mathsf T}
\mathbf{W}^{(s)}
\left(\mathbf{G}\mathbf{c}-\mathbf{z}^{(s)}\right)
+\mathrm{constant}.
\label{eq:IRLSquadratic}
\end{equation}
Introducing an upper-triangular Cholesky factor
$\mathbf{R}^{(s)}$ satisfying
$\mathbf{W}^{(s)}=
(\mathbf{R}^{(s)})^{\mathsf T}\mathbf{R}^{(s)}$,
we write Equation~\eqref{eq:IRLSquadratic} in least-squares form,
\begin{equation}
\mathcal{D}_{\mathrm{data}}(\mathbf{y},\mathbf{c})
\approx
\left\|\mathbf{A}_{\mathrm{d}}^{(s)}\mathbf{c}
-\mathbf{b}_{\mathrm{d}}^{(s)}\right\|_2^2
+\mathrm{constant},
\label{eq:IRLSapprox}
\end{equation}
where
\begin{equation}
\mathbf{A}_{\mathrm{d}}^{(s)}
=\sqrt{\gamma}\mathbf{R}^{(s)}\mathbf{G},
\qquad
\mathbf{b}_{\mathrm{d}}^{(s)}
=\sqrt{\gamma}\mathbf{R}^{(s)}\mathbf{z}^{(s)}.
\end{equation}
The factor $\sqrt{\gamma}$ accounts for the
scaling of the likelihood-derived discrepancy, and the
additive constant is independent of $\mathbf{c}$.
For the normalised deviance, this factor reduces to
$1/\sqrt{K}$.

The spline coefficients are then updated by solving the
stacked least-squares problem in Equation~\eqref{eq:stackedLS},
with $\mathbf{A}_{\mathrm{d}}$ and $\mathbf{b}_{\mathrm{d}}$
replaced by $\mathbf{A}_{\mathrm{d}}^{(s)}$ and
$\mathbf{b}_{\mathrm{d}}^{(s)}$, respectively.
For nonlinear DE models, the model contribution can also be
updated at each IRLS iteration using the current spline
approximation, as described in Section~\ref{sec:GPnonlinear}.
We note that the IRLS weights contained in $\mathbf{W}^{(s)}$
arise from the local likelihood approximation and are distinct
from the discrepancy weights $w_{\mathrm{d}}$ and $w_{\mathrm{m}}$,
which remain fixed during each IRLS spline update.

Solving the stacked least-squares problem gives a candidate
update $\mathbf{c}_{\mathrm{LS}}$, which can be damped according to
\begin{equation}
\mathbf{c}_{\mathrm{trial}}
=\mathbf{c}^{(s)}
+\alpha\left(\mathbf{c}_{\mathrm{LS}}-\mathbf{c}^{(s)}\right),
\qquad \alpha\in(0,1].
\label{eq:IRLSdamping}
\end{equation}
If the trial update is accepted, we set
$\mathbf{c}^{(s+1)}=\mathbf{c}_{\mathrm{trial}}$.
The damping parameter $\alpha$ controls the size of the update,
with $\alpha=1$ corresponding to a full least-squares update.
Damping can be used to maintain physical constraints and
improve numerical convergence.
For example, $\alpha$ can be reduced adaptively to obtain
a feasible update that does not increase the original
generalised profiling criterion.
Alternatively, a prescribed damping parameter can be used
throughout an IRLS fitting attempt, with the complete fitting
procedure repeated using a smaller value if required.

After each accepted update, the score, Fisher information
matrix, working response and corresponding least-squares
matrices are recalculated.
The IRLS iterations continue until the relative change in
the spline coefficients falls below a prescribed tolerance,
a maximum number of iterations is reached, or no acceptable
update can be obtained.
Depending on the implementation, an iteration limit can be
used to terminate the spline update, or convergence can be
required for the fitting attempt to be considered successful.
The particular damping strategies, acceptance criteria and
convergence tolerances are specified in the examples below.

The four computational cases considered here are summarised
in Table~\ref{tab:GPcomputationalSummary}.
\begin{table}[htbp]
\centering
\caption{Summary of the computational approaches used to
update the spline coefficients for different combinations
of observation models and DE residuals.}
\label{tab:GPcomputationalSummary}
\renewcommand{\arraystretch}{1.4}
\begin{tabular}{lll}
\hline
\rowcolor{gray!20}
\textbf{Observation model}
&
\textbf{Linear DE residual}
&
\textbf{Nonlinear DE residual}
\\
\hline
\cellcolor{gray!10} Additive Gaussian
&
Direct least squares~\cite{ConwaySimpson2026}
&
Iterated least squares~\cite{Simpson2026GP}
\\
\cellcolor{gray!10} Non-Gaussian
&
IRLS
&
IRLS with iterated linearisation
\\
\hline
\end{tabular}
\end{table}

The common feature of all four cases is that parameter estimation is performed without repeatedly solving the underlying DE model, while the spline coefficients are updated by solving linear least-squares problems. As emphasised by Green~\cite{Green1984}, a significant computational advantage of least-squares formulations is that they can exploit efficient, stable and readily available numerical linear algebra algorithms. This computational advantage is particularly important when parameter estimation must be repeated many times, as required for the bootstrap-based uncertainty quantification described next.

\subsection{Parametric bootstrap}
\label{sec:parametricBootstrap}

Suppose that generalised profiling applied to the observed data
$\mathbf{y}$ gives
$\widehat{\boldsymbol{\theta}}=\mathcal{A}(\mathbf{y})$,
where $\mathcal{A}$ denotes the complete generalised profiling
estimation procedure described above.
We solve the original DE model using the estimated parameter
vector to obtain the fitted trajectory
$\widehat{\mathbf{u}}(t)=
\mathbf{u}(t;\widehat{\boldsymbol{\theta}})$.
Bootstrap observations are generated from the DE solution
rather than the spline approximation, since the latter is used
as a computational device for parameter estimation.

Throughout the examples considered here, additional parameters
$\boldsymbol{\phi}$ in the observation model and the prescribed
initial conditions are assumed known and are held fixed during
generalised profiling and bootstrapping.
For bootstrap replicate $b=1,\ldots,B$, we generate synthetic
observations according to
\begin{equation}
\mathbf{Y}_k^{*(b)}
\sim\mathcal{F}\left(
\widehat{\mathbf{u}}(t_k),\boldsymbol{\phi}\right),
\qquad k=1,\ldots,K,
\end{equation}
using the same observation locations and observation model
as for the original data.
Applying generalised profiling to each bootstrap realisation
gives
$\widehat{\boldsymbol{\theta}}^{*(b)}
=\mathcal{A}(\mathbf{y}^{*(b)})$.
The resulting collection
$\{\widehat{\boldsymbol{\theta}}^{*(b)}\}_{b=1}^{B}$
provides an approximation to the sampling distribution of
the generalised profiling estimator under the fitted model.
Since the complete estimation procedure is repeated for each
bootstrap data set, the bootstrap characterises the sampling
behaviour of the estimator, including the effects of spline
initialisation, adaptive discrepancy weights, parameter
constraints and numerical termination criteria.

For some combinations of DE models and observation processes,
generalised profiling may fail to produce a numerically
acceptable parameter estimate for a particular bootstrap data
set.
When necessary, the estimation procedure can be repeated using
modified numerical settings, such as reducing the  IRLS damping
parameter, while retaining the same bootstrap data set.
If all prescribed fitting attempts are unsuccessful, the data
set can be discarded and replaced by an independently generated
bootstrap data set.
Accordingly, $B$ denotes the number of retained successful
bootstrap estimates.
When unsuccessful data sets are discarded, the resulting
bootstrap distribution approximates the sampling distribution
conditional on successful estimation.
The numerical acceptance criteria and retry strategies are
regarded as part of the estimation procedure and are specified
in the relevant examples where we find that re-starts and data discarding are relatively rare.

\subsection{Parameter confidence intervals and regions}
\label{sec:reflectedBootstrap}
\label{sec:jointConfidence}

The parametric bootstrap provides an approximation to the
sampling distribution of the estimation error~\cite{EfronTibshirani1993,
Wasserman2004}.
The bootstrap principle gives
$\widehat{\boldsymbol{\theta}}-\boldsymbol{\theta}
\approx
\widehat{\boldsymbol{\theta}}^{*}
-\widehat{\boldsymbol{\theta}}$,
where the approximation is distributional rather than a pointwise
equality for individual bootstrap replicates.
Rearranging  gives the reflected bootstrap samples~\cite{EfronTibshirani1993}
\begin{equation}
\boldsymbol{\theta}_{\mathrm{conf}}^{*(b)}
=2\widehat{\boldsymbol{\theta}}
-\widehat{\boldsymbol{\theta}}^{*(b)},
\qquad b=1,\ldots,B.
\label{eq:reflectedBootstrap}
\end{equation}
The distribution of these reflected samples is used
to construct confidence intervals and regions.

When parameters are constrained (e.g. positive rates), reflection can be performed
in a transformed parameter space to ensure that the reflected
samples correspond to admissible physical parameter values.
Let $\boldsymbol{\psi}=\mathcal{T}(\boldsymbol{\theta})$,
where $\mathcal{T}$ is an invertible parameter transformation.
The reflected samples in transformed parameter space are
$\boldsymbol{\psi}_{\mathrm{conf}}^{*(b)}
=2\mathcal{T}(\widehat{\boldsymbol{\theta}})
-\mathcal{T}(\widehat{\boldsymbol{\theta}}^{*(b)})$,
which are mapped back to physical parameter space according to
$\boldsymbol{\theta}_{\mathrm{conf}}^{*(b)}
=\mathcal{T}^{-1}
(\boldsymbol{\psi}_{\mathrm{conf}}^{*(b)})$.  Different transformations can be applied to different
components of the parameter vector, where relevant.
While suitable transformations can enforce parameter
constraints, the admissibility of the resulting model
trajectories also depends on the structure of the DE model.

For an individual parameter, a nominal $100q\,\%$ confidence
interval is constructed using the empirical quantiles
$(1-q)/2$ and $(1+q)/2$ of the corresponding reflected bootstrap
samples, where $q\in(0,1)$ denotes the nominal confidence level.
For a parameter vector with $P>1$, we can additionally construct
joint confidence regions that account for dependence between
parameter estimates.

Let $\boldsymbol{\xi}\in\mathbb{R}^{d}$ denote the parameter
coordinates used to construct a confidence region.
These coordinates can correspond to the original parameter
vector, a transformed parameter vector, or a subset of either
vector when constructing a marginal confidence region.
We denote the corresponding reflected bootstrap samples by
$\{\boldsymbol{\xi}_{\mathrm{conf}}^{*(b)}\}_{b=1}^{B}$
and construct a kernel density estimate (KDE),
$\widehat{f}_{\mathrm{conf}}(\boldsymbol{\xi})$,
from these samples.
The nominal $100q\,\%$ highest-density confidence region
is defined by
\begin{equation}
\mathcal{C}_q =
\left\{\boldsymbol{\xi}:
\widehat{f}_{\mathrm{conf}}(\boldsymbol{\xi})\geq c_q\right\},
\label{eq:KDEregion}
\end{equation}
where the density threshold $c_q$ satisfies
$\int_{\mathcal{C}_q}
\widehat{f}_{\mathrm{conf}}(\boldsymbol{\xi})
\,\mathrm{d}\boldsymbol{\xi}=q$.We construct $\widehat{f}_{\mathrm{conf}}$ using multivariate
Gaussian kernels with diagonal bandwidth
matrices~\cite{Silverman1986}.
The density threshold $c_q$ can be estimated using either
grid-based numerical integration or Monte Carlo integration.

For grid-based numerical integration, the KDE is evaluated
on a uniformly spaced grid in the relevant parameter space,
with the resulting density values denoted by
$f_1,\ldots,f_H$, where $H$ is the total number of grid points.
Let $f_{(1)},\ldots,f_{(H)}$ denote these density values
sorted in decreasing order.
The cumulative probability mass associated with the $h$
largest density values is approximated by
\[
P_h=
\left.\sum_{j=1}^{h}f_{(j)}
\middle/
\sum_{j=1}^{H}f_{(j)}\right.,
\qquad h=1,\ldots,H.
\]
Here, the grid-cell volume cancels because the cumulative
probability mass is normalised by the total estimated
probability mass on the grid.
The density threshold is then estimated as
$\widehat{c}_q=f_{(h_q)}$, where
$h_q=\min\{h:P_h\geq q\}$.
We use the \texttt{KernelDensity.jl} package in
Julia~\cite{KernelDensityJL} to construct the grid-based
bivariate KDEs.
When assessing membership of a grid-based confidence region
in the coverage experiments, we use the density at the
nearest grid point, with points outside the KDE grid
classified as lying outside the confidence region.

Alternatively, the density threshold can be estimated using
Monte Carlo integration by drawing parameter vectors
$\boldsymbol{\xi}^{(a)}\sim\widehat{f}_{\mathrm{conf}}$,
$a=1,\ldots,A$.
Each draw is generated by selecting one of the reflected
bootstrap samples uniformly at random and adding an
independent Gaussian perturbation with the covariance
matrix of the corresponding kernel.
The density threshold is estimated from
\begin{equation}
\widehat{c}_q =
\operatorname{quantile}_{1-q}
\left\{
\widehat{f}_{\mathrm{conf}}(\boldsymbol{\xi}^{(a)})
\right\}_{a=1}^{A}.
\label{eq:KDEthreshold}
\end{equation}
In this case, membership of the confidence region can be
assessed by evaluating the Gaussian kernel mixture density
directly at the parameter vector of interest.

Under either numerical approach, the confidence region is
constructed using $\widehat{c}_q$ in
Equation~\eqref{eq:KDEregion}.
Both approaches approximate the same highest-density region,
although grid-based integration introduces discretisation
and finite-domain truncation errors, whereas Monte Carlo
integration introduces sampling variability in the estimated
density threshold.
The choice of numerical integration procedure and, where
applicable, the number of Monte Carlo samples $A$ are
specified for the individual examples.

Bandwidths are selected using Scott's rule~\cite{Scott1992}.
For a $d$-dimensional KDE constructed from $B$ reflected
bootstrap samples, the bandwidth in coordinate $p$ is
\begin{equation}
h_p=s_p B^{-1/(d+4)}, \qquad p=1,\ldots,d,
\end{equation}
where $s_p$ is the sample standard deviation of the reflected
bootstrap samples in coordinate $p$.
The covariance matrix associated with each Gaussian kernel
is therefore
$\operatorname{diag}(h_1^2,\ldots,h_d^2)$.
For a joint confidence region involving all model parameters,
$d=P$, whereas for a bivariate marginal confidence region,
$d=2$.
Although the individual Gaussian kernels have diagonal
covariance matrices, their mixture can accommodate
dependence, skewness and non-elliptical structure in the
joint sampling distribution of the parameter estimates.

When reflection is performed in transformed parameter space,
the KDE and highest-density region are constructed in that
space and the resulting confidence region can be mapped
back to physical parameter space using $\mathcal{T}^{-1}$.
The mapped region is not necessarily a highest-density
region in physical parameter space.
The nominal confidence level $q$ corresponds to the
probability mass of the highest-density region under
the fitted KDE and does not, in general, guarantee
frequentist coverage equal to $q$.

\subsection{Frequentist coverage and calibration}
\label{sec:coverage}

A confidence region with nominal confidence level $q$
does not necessarily have frequentist coverage equal to $q$
in finite samples~\cite{EfronTibshirani1993}.
We therefore use repeated simulation experiments to assess
the calibration of the confidence regions~\cite{Morris2019}.  We let $\boldsymbol{\theta}_0$ and $\boldsymbol{\phi}_0$ denote
the true DE model and observation-model parameter vectors,
respectively, used to generate synthetic data.
For outer simulation $m=1,\ldots,M$, we independently
generate a data set according to
$\mathbf{Y}_k^{(m)}
\sim\mathcal{F}\left(
\mathbf{u}(t_k;\boldsymbol{\theta}_0),
\boldsymbol{\phi}_0\right)$,
for $k=1,\ldots,K$.
Applying generalised profiling gives
$\widehat{\boldsymbol{\theta}}^{(m)}
=\mathcal{A}(\mathbf{y}^{(m)})$.
A complete parametric bootstrap with $B$ retained replicates
is then performed about each
$\widehat{\boldsymbol{\theta}}^{(m)}$,
giving a confidence region $\mathcal{C}_q^{(m)}$
constructed as described in
Section~\ref{sec:jointConfidence}.

For each outer simulation, we record the coverage indicator
$Z_m(q)=\mathbf{1}
\{\boldsymbol{\xi}_0\in\mathcal{C}_q^{(m)}\}$,
where $\boldsymbol{\xi}_0$ denotes the true parameter vector
expressed in the coordinates used to construct the
confidence region.
For a joint confidence region constructed in the original
parameter space, $\boldsymbol{\xi}_0=\boldsymbol{\theta}_0$,
whereas for a joint confidence region constructed in
transformed parameter space,
$\boldsymbol{\xi}_0=\mathcal{T}(\boldsymbol{\theta}_0)$.
For marginal confidence regions, coverage can be assessed
using the corresponding subset of the true parameter vector.

When an outer simulation fails to produce an acceptable
parameter estimate or complete the associated bootstrap
calculation, the outer data set can be discarded and replaced
by an independently generated data set.
Accordingly, $M$ denotes the number of successfully completed
outer simulations.
When unsuccessful outer data sets are discarded, the
resulting empirical coverage estimates are conditional on
successful completion of the estimation and confidence-region
construction procedure.
The frequency of unsuccessful simulations and any numerical
retries are therefore relevant diagnostics when interpreting
coverage.

The empirical coverage probability is $\widehat{\operatorname{Cov}}(q)
=(1/M)\sum_{m=1}^{M}Z_m(q)$, with corresponding Monte Carlo standard error
$\operatorname{MCSE}(q)
=\sqrt{\widehat{\operatorname{Cov}}(q)
[1-\widehat{\operatorname{Cov}}(q)]/M}$.
The Monte Carlo standard error quantifies the uncertainty
in the estimated coverage probability arising from the
finite number of independent outer simulations~\cite{Morris2019}.
The finite bootstrap sample size and the numerical procedure
used to construct each confidence region, including any
Monte Carlo integration of the KDE, are part of the
confidence-region construction procedure being assessed.

We assess calibration by comparing empirical coverage
$\widehat{\operatorname{Cov}}(q)$ with the nominal confidence
level $q$ over a range of confidence levels.
For a well-calibrated procedure, empirical coverage should
agree with the nominal confidence level up to Monte Carlo
uncertainty.
These coverage assessments are specific to the true model
parameters, observation process and experimental design
used to generate the synthetic data.
We also examine the sampling bias and variance of the
generalised profiling estimates and compare their
repeated-sampling variability with the corresponding
bootstrap variability to help explain departures from
nominal coverage.

\subsection{Confidence and prediction intervals}
\label{sec:PredictionConfidence}

Parameter uncertainty can be propagated through the original
DE model to quantify uncertainty in the underlying deterministic
trajectory~\cite{Vardeman1992,Simpson2025Inference}.
The fitted trajectory is
$\widehat{\mathbf{u}}(t)
=\mathbf{u}(t;\widehat{\boldsymbol{\theta}})$,
and the trajectory associated with bootstrap replicate $b$ is
$\mathbf{u}^{*(b)}(t)
=\mathbf{u}(t;\widehat{\boldsymbol{\theta}}^{*(b)})$.
When direct reflection in trajectory space is admissible,
the basic-bootstrap construction gives
\begin{equation}
\mathbf{u}_{\mathrm{conf}}^{*(b)}(t)
=2\widehat{\mathbf{u}}(t)-\mathbf{u}^{*(b)}(t).
\label{eq:reflectedtrajectory}
\end{equation}
This construction approximates uncertainty in the deterministic
trajectory by reflecting the bootstrap estimation errors
directly in trajectory space.

When direct reflection can produce trajectories that violate
physical or probabilistic constraints, an alternative
approach is to propagate the reflected parameter samples
constructed in Section~\ref{sec:reflectedBootstrap}
through the original DE model,
\begin{equation}
\mathbf{u}_{\mathrm{conf}}^{*(b)}(t)
=\mathbf{u}(t;\boldsymbol{\theta}_{\mathrm{conf}}^{*(b)}).
\end{equation}
For constrained parameters, reflection is performed
in a suitable transformed parameter space before mapping
back to physical parameter space.
In the constrained examples considered here, admissible
reflected parameter values produce trajectories satisfying
the state constraints required by the observation models.
In general, direct reflection of model trajectories and
propagation of reflected parameter samples through the
original DE model are not mathematically equivalent.

Under either construction, the collection
$\{\mathbf{u}_{\mathrm{conf}}^{*(b)}(t)\}_{b=1}^{B}$
provides a simulation-based uncertainty sample for the
deterministic trajectory.
All $B$ retained bootstrap samples are used in this
construction, without restricting the samples to those
lying within a particular parameter confidence region.
For dependent variable $i$, nominal pointwise $100q\,\%$
confidence limits are obtained from
\begin{equation}
\begin{aligned}
u_{i,\mathrm{lower}}(t)
&=\operatorname{quantile}_{(1-q)/2}
\left\{u_{i,\mathrm{conf}}^{*(b)}(t)\right\}_{b=1}^{B},\\
u_{i,\mathrm{upper}}(t)
&=\operatorname{quantile}_{(1+q)/2}
\left\{u_{i,\mathrm{conf}}^{*(b)}(t)\right\}_{b=1}^{B}.
\end{aligned}
\end{equation}

Whereas confidence intervals quantify uncertainty in the
deterministic DE solution arising from parameter estimation,
prediction intervals for future observations additionally
account for variability associated with the observation
process~\cite{Vardeman1992,Simpson2025Inference}.
A future observation at time $t$ is described by
$\mathbf{Y}_{\mathrm{new}}(t)
\sim\mathcal{F}\left(
\mathbf{u}(t;\boldsymbol{\theta}),\boldsymbol{\phi}\right)$.
We generate predictive bootstrap observations conditional
on each confidence trajectory according to
\begin{equation}
\mathbf{Y}_{\mathrm{pred}}^{*(b)}(t)
\sim\mathcal{F}\left(
\mathbf{u}_{\mathrm{conf}}^{*(b)}(t),
\boldsymbol{\phi}\right),
\qquad b=1,\ldots,B,
\end{equation}
provided that the confidence trajectories satisfy the
constraints required by the observation model.
This construction applies to both approaches for generating
confidence trajectories, with no additional reflection
performed at the observation stage.

For example, for a scalar DE model with additive Gaussian
observations, the predictive bootstrap samples are
\begin{equation}
Y_{\mathrm{pred}}^{*(b)}(t)
=u_{\mathrm{conf}}^{*(b)}(t)
+\varepsilon_{\mathrm{new}}^{*(b)}(t),
\qquad
\varepsilon_{\mathrm{new}}^{*(b)}(t)
\sim\mathcal{N}(0,\sigma^2),
\end{equation}
where the observation errors are generated independently
of the bootstrap parameter estimates.
When direct trajectory reflection is used, this expression
corresponds to approximating the prediction error
$Y_{\mathrm{new}}(t)-\widehat{u}(t)$ by combining the
reflected bootstrap estimation error with independent
future observation variability.

Nominal pointwise $100q\,\%$ prediction intervals are obtained
from the empirical quantiles $(1-q)/2$ and $(1+q)/2$
of the predictive bootstrap samples for each dependent
variable.
These intervals account for uncertainty in parameter
estimation and variability in future observations.
For PDE models, the same constructions are applied at
individual space--time locations.

Both the confidence and prediction intervals constructed
here are pointwise rather than simultaneous intervals.
While the repeated simulation experiments described in
Section~\ref{sec:coverage} assess the frequentist coverage
of joint parameter confidence regions, we do not separately
assess the frequentist coverage of the trajectory confidence
intervals or prediction intervals.

\section{Results and Discussion}\label{sec:R&D}

We will now illustrate the estimation--identifiability--prediction workflow
using three case studies involving linear and nonlinear DE models
with Gaussian, multinomial and Poisson observations.
Two ODE-based examples are presented in
Sections~\ref{sec:Logistic}--\ref{sec:Compartment}, and a third
example in Section~\ref{sec:ADE} extends the framework to PDE
models~\cite{ConwaySimpson2026}.
For each example, we perform five generalised profiling iterations
after initialisation, construct parameter confidence regions using
$B=1000$ retained parametric bootstrap estimates, and assess
frequentist coverage using $M=500$ successfully completed outer
simulations at nominal confidence levels
$q=0.950,0.955,\ldots,0.995$.
For the ODE examples, we evaluate the DE discrepancy using
$L=1001$ uniformly spaced fine-grid points.
We present nominal $95\%$ parameter confidence regions and
pointwise $95\%$ confidence and prediction intervals.

\subsection{Logistic growth}\label{sec:Logistic}

We first consider the logistic growth model for population
density $u(t)>0$,
\begin{equation}
\dfrac{\mathrm{d}u(t)}{\mathrm{d}t}
=\lambda u(t)\left(1-\frac{u(t)}{\kappa}\right),
\label{eq:Logisticmodel}
\end{equation}
where $\lambda>0$ is the population growth rate and $\kappa>0$
is the carrying capacity density.
The logistic growth model is widely used to describe biological
population growth, including populations of
cells~\cite{Jin2017,Sherratt1990,Simpson2024FisherKPP},
forests~\cite{Acevedo2012,Hughes2025} and
humans~\cite{LaPolice2025,Steele1998}.
This two-parameter model allows us to visualise joint parameter
uncertainty directly in the $(\lambda,\kappa)$ parameter space.
We assume independent additive Gaussian observations, $Y_k=u(t_k;\boldsymbol{\theta})+\varepsilon_k$, with $\varepsilon_k\sim\mathcal{N}(0,\sigma^2)$, for $k=1,\ldots,K$, where $\boldsymbol{\theta}=(\lambda,\kappa)^{\mathsf T}$.
We treat $\sigma$ as a known constant, which may be estimated
independently from data~\cite{Hines2014}, although it is also
possible to estimate $\sigma$ together with the DE
parameters~\cite{Simpson2026GP}.

\begin{figure}[htpb]
\centering
\includegraphics[width=1.00\textwidth]{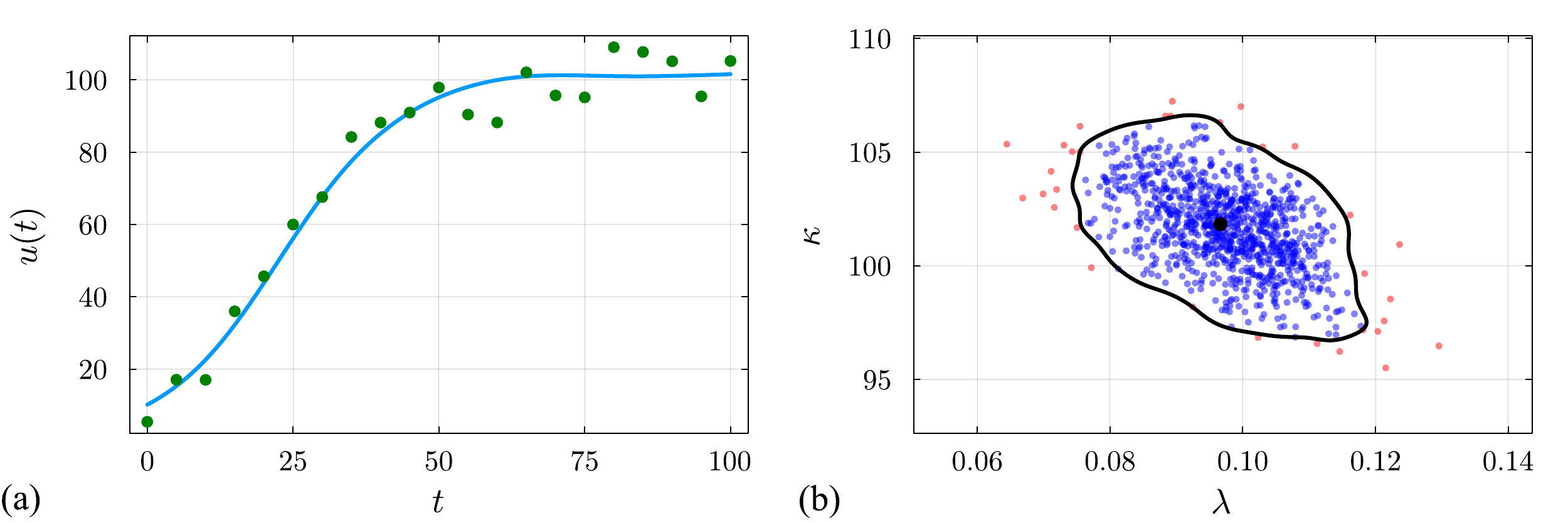}
\caption{Generalised profiling and simulation-based parameter
uncertainty for the logistic growth model.
(a) Synthetic Gaussian observations (green circles) generated
using $\boldsymbol{\theta}_0=(0.1,100)^{\mathsf T}$,
$\sigma=5$ and $u(0)=10$, at times $t=0,5,10,\ldots,100$.
The generalised profiling spline approximation (solid curve)
corresponds to
$\widehat{\boldsymbol{\theta}}
=(0.09663,101.83)^{\mathsf T}$.
(b) Reflected bootstrap samples in $(\lambda,\kappa)$ parameter
space obtained from $B=1000$ bootstrap replicates.
Blue and red points lie inside and outside the nominal $95\%$
highest-density confidence region, respectively.
The solid black curve denotes the confidence-region boundary,
and the black circle denotes the generalised profiling estimate.}
\label{Fig:1}
\end{figure}

Data in Figure~\ref{Fig:1}(a) are generated using the true
parameter vector $\boldsymbol{\theta}_0=(0.1,100)^{\mathsf T}$,
with $\sigma=5$ and $u(0)=10$.
Observations are generated at $t=0,5,10,\ldots,100$, giving
$K=21$ observations.
We initialise the cubic spline by interpolating the observations
and use the Gaussian data discrepancy in
Equation~\eqref{eq:GaussianDiscrepancy}.
Each generalised profiling iteration comprises a bounded
Nelder--Mead parameter update followed by an undamped
least-squares spline update using Picard iteration, with adaptive discrepancy weights.
This gives
$\widehat{\boldsymbol{\theta}}
=(\widehat{\lambda},\widehat{\kappa})^{\mathsf T}
=(0.09663,101.83)^{\mathsf T}$.
The corresponding spline approximation in
Figure~\ref{Fig:1}(a) shows good agreement with the observations.

Figure~\ref{Fig:1}(b) shows the reflected bootstrap samples and
the corresponding nominal $95\%$ highest-density confidence region,
constructed using grid-based KDE integration
(Section~\ref{sec:jointConfidence}).
The shape of the region reveals negative dependence between
the estimates of $\lambda$ and $\kappa$, while its relatively
limited extent indicates that both parameters are 
well identified by these data.
This confidence region is analogous to a likelihood ratio-derived
confidence region in conventional likelihood-based
inference~\cite{Wasserman2004}.
However, since Equation~\eqref{eq:GPobjective} defines a
penalised estimation criterion rather than a log-likelihood,
a confidence threshold based on Wilks'
theorem~\cite{Wilks1938} is not directly applicable.
We instead characterise uncertainty through the sampling
behaviour of the complete generalised profiling estimator.

\begin{figure}[htpb]
\centering
\includegraphics[width=1.00\textwidth]{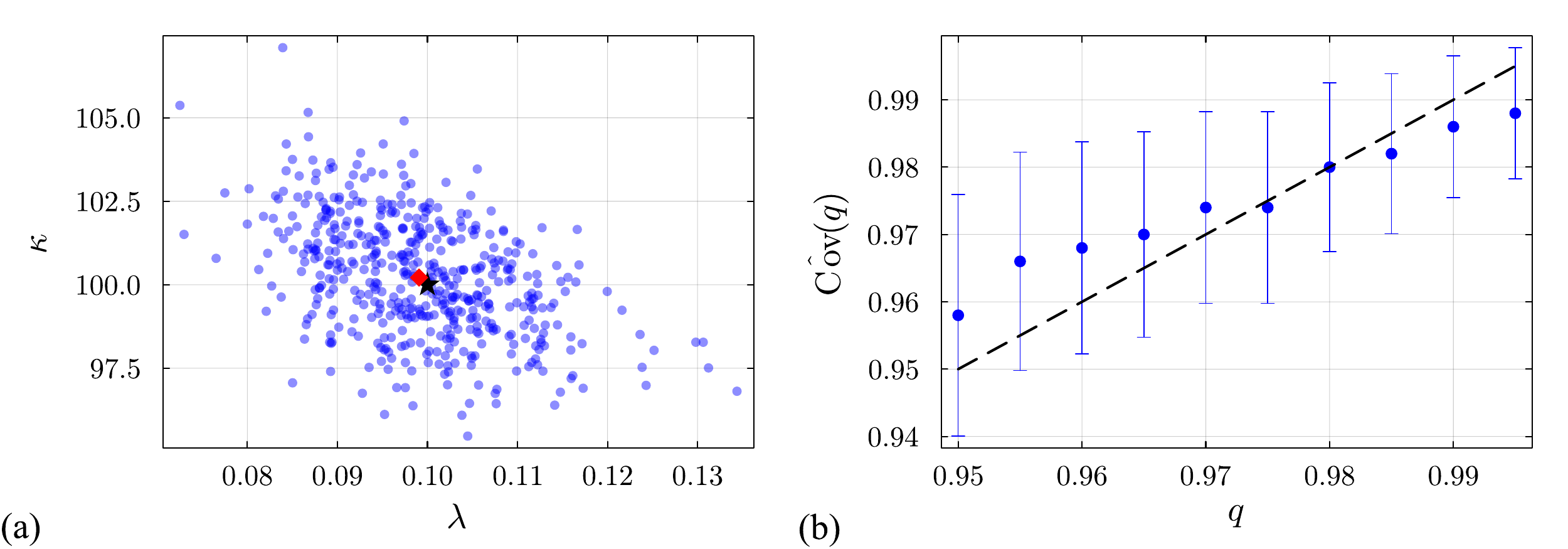}
\caption{Repeated-simulation assessment of parameter estimation
and confidence-region calibration for the logistic growth model.
(a) Sampling distribution of the generalised profiling estimates
$(\widehat{\lambda},\widehat{\kappa})^{\mathsf T}$ obtained from
$M=500$ independent synthetic data sets generated using
$\boldsymbol{\theta}_0=(0.1,100)^{\mathsf T}$ and $\sigma=5$.
Blue points denote individual estimates, the black star denotes
the true parameter vector, and the red diamond denotes the mean
parameter estimate.
(b) Empirical coverage probability
$\widehat{\operatorname{Cov}}(q)$ of the joint parameter confidence
regions as a function of the nominal confidence level $q$.
Each outer simulation uses $B=1000$ bootstrap replicates.
Vertical error bars show $\pm2\,\operatorname{MCSE}(q)$,
and the dashed black line denotes ideal calibration,
$\widehat{\operatorname{Cov}}(q)=q$.}
\label{fig:F2}
\end{figure}

The repeated-sampling distribution in Figure~\ref{fig:F2}(a)
is centred close to the true parameter vector, indicating
little bias in the generalised profiling estimator.
The negative dependence between parameter estimates observed
in Figure~\ref{Fig:1}(b) is also evident in the repeated-sampling
distribution.
Using grid-based KDE integration, we find that empirical
coverage in Figure~\ref{fig:F2}(b) is close to the nominal
confidence level throughout the range considered.
At $q=0.95$, empirical coverage is $0.958$, with a Monte Carlo
standard error of $0.0090$.
These results indicate approximately nominal finite-sample
coverage for this well-identified Gaussian example.

\begin{figure}[htpb]
\centering
\includegraphics[width=1.00\textwidth]{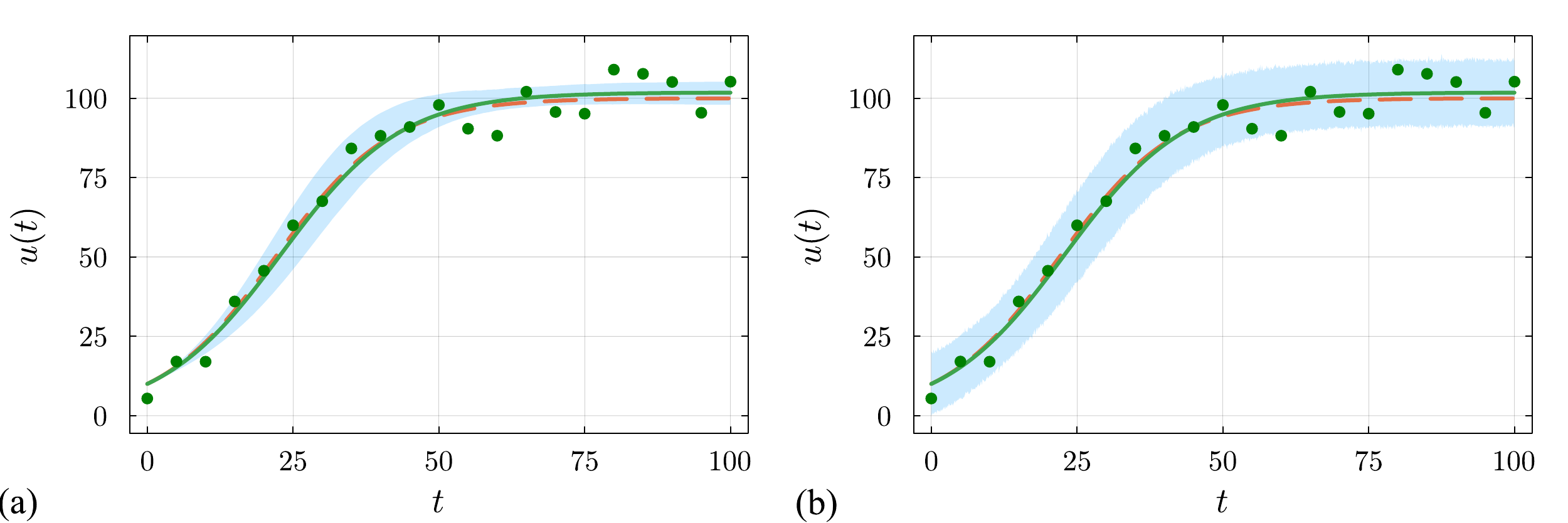}
\caption{Simulation-based uncertainty in model predictions
for the logistic growth model.
(a) Pointwise $95\%$ confidence interval for the deterministic
trajectory $u(t)$, constructed using $B=1000$ reflected bootstrap
trajectories.
(b) Pointwise $95\%$ prediction interval for future observations,
constructed by adding independent Gaussian observation noise
with $\sigma=5$ to each confidence trajectory.
In both panels, green circles denote synthetic observations,
dashed curves denote ODE solutions evaluated at the true
parameters $\boldsymbol{\theta}_0=(0.1,100)^{\mathsf T}$,
and solid curves denote ODE solutions evaluated at the
estimated parameters
$\widehat{\boldsymbol{\theta}}=(0.09663,101.83)^{\mathsf T}$.
Shaded regions denote the corresponding confidence and
prediction intervals.}
\label{fig:F3}
\end{figure}

Figure~\ref{fig:F3} shows nominal pointwise $95\%$ confidence and
prediction intervals for the deterministic trajectory and future stochastic
Gaussian observations, respectively.
Confidence intervals are constructed by direct reflection
of the bootstrap trajectories using
Equation~\eqref{eq:reflectedtrajectory}.
The narrow confidence interval is consistent with the
well-identified parameters in Figures~\ref{Fig:1}--\ref{fig:F2},
whereas the wider prediction interval reflects additional
observation variability.

\subsection{Compartment models}\label{sec:Compartment}

Compartment models describe transitions between discrete states
and arise naturally in infectious-disease
modelling~\cite{Allen2007} and chemical reaction
networks~\cite{Feinberg2019}.
Their relatively simple mathematical structure makes them useful
for investigating parameter estimation and
identifiability~\cite{He2010,Tuncer2018,Meshkat2015,Szederkenyi2012}.

We consider a chemical reaction network involving three chemical
species, $U_i$ for $i=1,2,3$,
\begin{equation}
U_1
\underset{k_{21}}{\stackrel{k_{12}}{\rightleftharpoons}}
U_2
\stackrel{k_{23}}{\longrightarrow}
U_3,
\label{eq:CRN0}
\end{equation}
where the dynamics under mass-action kinetics are described by
the system of first-order ODEs
\begin{subequations}\label{eq:CRN}
\begin{align}
\dfrac{\mathrm{d}u_1(t)}{\mathrm{d}t}
&=-k_{12}u_1(t)+k_{21}u_2(t),
\label{eq:CRN1}\\
\dfrac{\mathrm{d}u_2(t)}{\mathrm{d}t}
&=k_{12}u_1(t)-(k_{21}+k_{23})u_2(t),
\label{eq:CRN2}\\
\dfrac{\mathrm{d}u_3(t)}{\mathrm{d}t}
&=k_{23}u_2(t),
\label{eq:CRN3}
\end{align}
\end{subequations}
with $u_i(t)\geq0$ denoting the deterministic abundance of
species $i$.
Summing Equations~\eqref{eq:CRN1}--\eqref{eq:CRN3} gives
$\sum_{i=1}^{3}u_i(t)=N$ for all $t\geq0$, where $N$ is the
fixed integer number of molecules in the system.
While the deterministic abundances are real-valued,
observations correspond to non-negative integer counts.
We assume $\mathbf{Y}_k\sim
\operatorname{Multinomial}\left(N,\mathbf{p}(t_k)\right)$, for $k=1,\ldots,K$, where $\mathbf{Y}_k=(Y_{1k},Y_{2k},Y_{3k})^{\mathsf T}$,
$\mathbf{p}(t)=(p_1(t),p_2(t),p_3(t))^{\mathsf T}$,
and $p_i(t)=u_i(t)/N$.
To incorporate conservation into generalised profiling,
we construct independent spline approximations for $u_1(t)$
and $u_2(t)$ and obtain the third approximation from
$\widetilde{u}_3(t)
=N-\widetilde{u}_1(t)-\widetilde{u}_2(t)$.

\begin{figure}[htpb]
\centering
\includegraphics[width=1.00\textwidth]{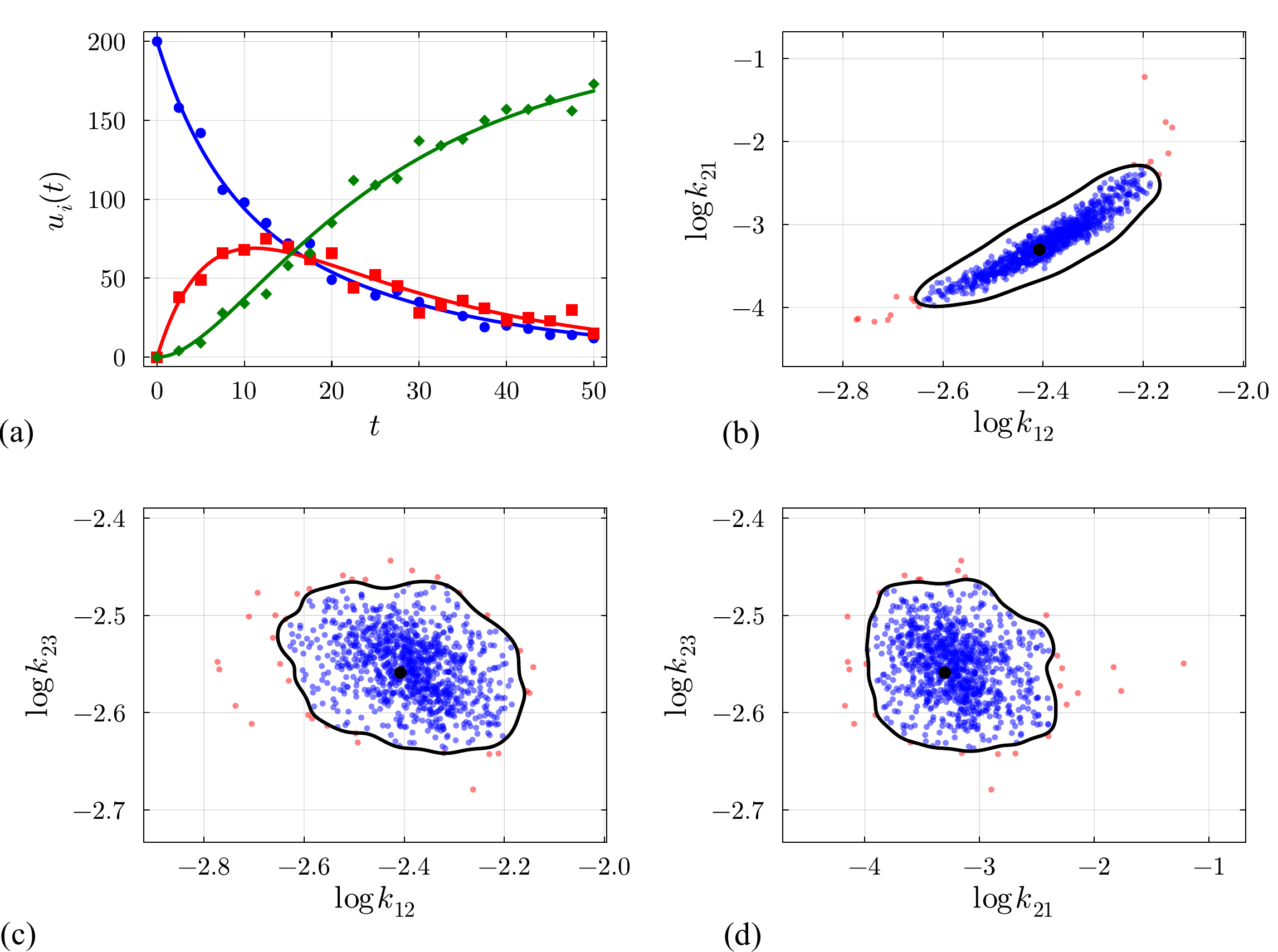}
\caption{Generalised profiling and simulation-based parameter
uncertainty for the compartment model.
(a) Synthetic multinomial observations generated using $N=200$
and $\boldsymbol{\theta}_0=(0.10,0.05,0.08)^{\mathsf T}$,
at times $t=0,2.5,5,\ldots,50$.
Blue circles, red squares and green diamonds denote observations
from compartments $U_1$, $U_2$ and $U_3$, respectively.
The generalised profiling spline approximations (solid curves)
correspond to
$\widehat{\boldsymbol{\theta}}
=(0.09002,0.03679,0.07739)^{\mathsf T}$.
(b)--(d) Bivariate marginal uncertainty in
$(\log k_{12},\log k_{21})$,
$(\log k_{12},\log k_{23})$ and
$(\log k_{21},\log k_{23})$, respectively.
Points denote reflected bootstrap samples obtained from
$B=1000$ bootstrap replicates in log-parameter space.
Blue and red points lie inside and outside the nominal $95\%$
highest-density confidence regions, respectively.
The solid black curves denote the confidence-region boundaries,
and the black circles denote the corresponding transformed
generalised profiling estimates.}
\label{fig:F4}
\end{figure}

Synthetic multinomial observations in Figure~\ref{fig:F4}(a)
are generated using $N=200$ and the true parameter vector
$\boldsymbol{\theta}_0=(0.10,0.05,0.08)^{\mathsf T}$,
where $\boldsymbol{\theta}=(k_{12},k_{21},k_{23})^{\mathsf T}$.
Initially, all molecules are in species $U_1$, so that
$\mathbf{u}(0)=(N,0,0)^{\mathsf T}$.
Observations are generated at $t=0,2.5,5,\ldots,50$, giving
$K=21$ vector-valued observations.
To preserve positivity when constructing reflected bootstrap
samples, we introduce the transformed parameter vector
$\boldsymbol{\psi}=\mathcal{T}(\boldsymbol{\theta})
=(\log k_{12},\log k_{21},\log k_{23})^{\mathsf T}$,
with true value
$\boldsymbol{\psi}_0
\approx(-2.30259,-2.99573,-2.52573)^{\mathsf T}$.

We use the normalised multinomial deviance in
Equation~\eqref{eq:deviance}, with $\gamma=1/K$
and $\ell_{\mathrm{ref}}=\ell_{\mathrm{sat}}$.
The ODE discrepancy includes the residuals of all three
equations in Equation~\eqref{eq:CRN}.
Parameter updates exploit the linear dependence of the ODE
residual on the physical rate parameters, subject to parameter
constraints.
We use a relative IRLS convergence tolerance of $10^{-6}$
and a maximum of five IRLS iterations per spline update,
with adaptive step halving to maintain positive
abundances.
This gives
$\widehat{\boldsymbol{\theta}}
=(\widehat{k}_{12},\widehat{k}_{21},\widehat{k}_{23})^{\mathsf T}
=(0.09002,0.03679,0.07739)^{\mathsf T}$.
The spline approximations in Figure~\ref{fig:F4}(a) show
good agreement with the observed dynamics across all
three compartments.

Figures~\ref{fig:F4}(b)--(d) show reflected bootstrap samples
and the corresponding nominal $95\%$ bivariate marginal confidence
regions in log-parameter space, constructed using grid-based
KDE integration.  As with the reflected bootstrap samples for the logistic model in Figure \ref{Fig:1}(b), these samples and their distribution provides a means of assessing parameter identifiability.
The elongated confidence region for $(\log k_{12},\log k_{21})$ indicates that changes in these
two rates can partially compensate for one another, consistent
with the structure of the reaction network~\eqref{eq:CRN0}.
The rate parameter $k_{23}$ is comparatively well constrained,
whereas $k_{12}$ and $k_{21}$ are less well distinguished by
the data.
Increasing $N$ or increasing the frequency of observations
produces narrower confidence regions (results not shown),
consistent with the structural identifiability of
Equation~\eqref{eq:CRN} under perfect observations of all
three compartments.

\begin{figure}[htp]
\centering
\includegraphics[width=1.00\textwidth]{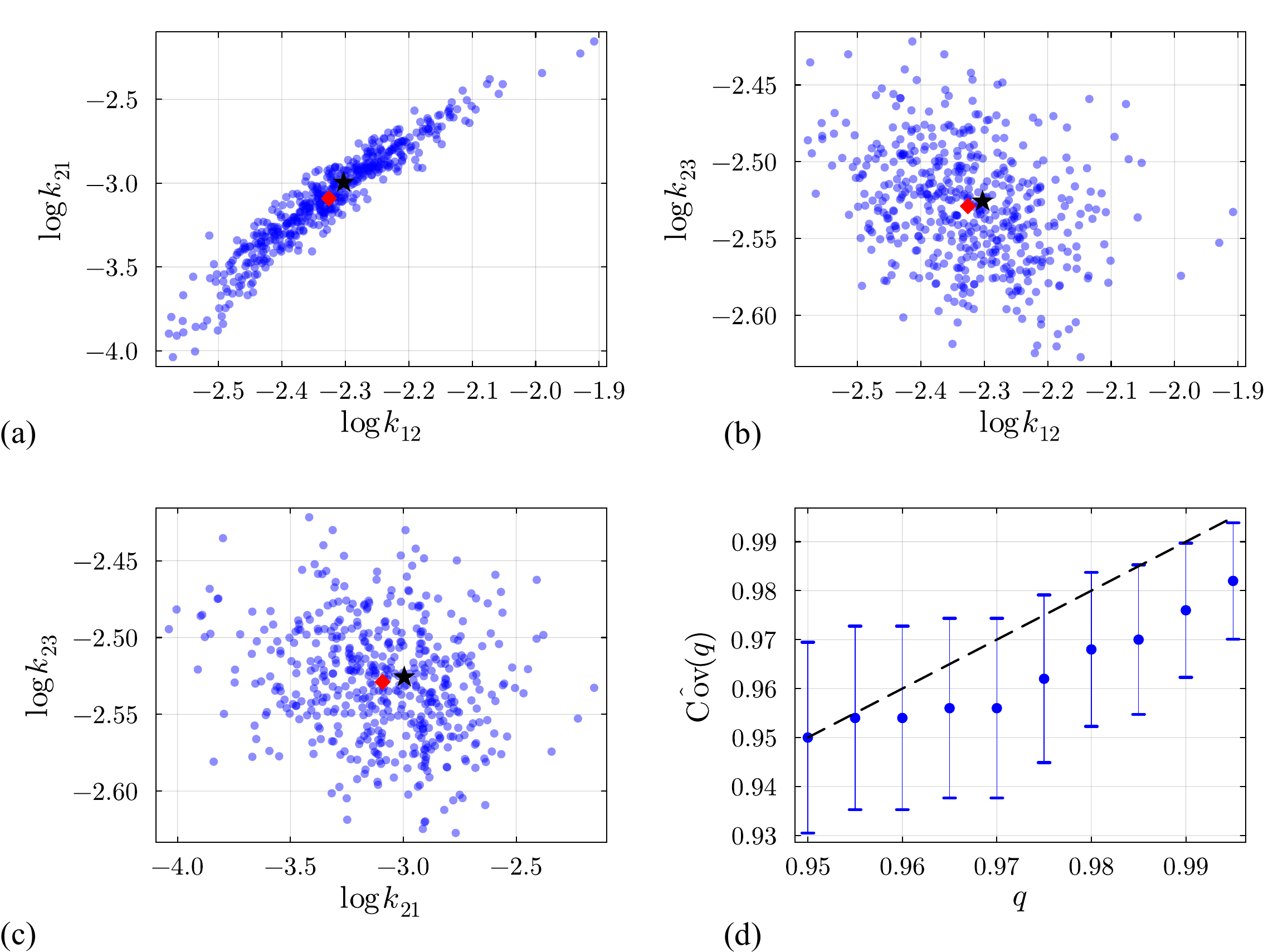}
\caption{Repeated-simulation assessment of parameter estimation
and confidence-region calibration for the compartment model.
(a)--(c) Bivariate marginal sampling distributions of the
generalised profiling estimates
$(\log\widehat{k}_{12},\log\widehat{k}_{21})$,
$(\log\widehat{k}_{12},\log\widehat{k}_{23})$ and
$(\log\widehat{k}_{21},\log\widehat{k}_{23})$, respectively,
obtained from $M=500$ independent synthetic data sets generated
using $\boldsymbol{\theta}_0=(0.10,0.05,0.08)^{\mathsf T}$.
Blue points denote individual estimates, black stars denote
the corresponding true transformed parameters, and red diamonds
denote the mean transformed parameter estimates.
(d) Empirical coverage probability
$\widehat{\operatorname{Cov}}(q)$ of the joint three-dimensional
confidence regions in log-parameter space as a function of
the nominal confidence level $q$.
Each outer simulation uses $B=1000$ bootstrap replicates.
Vertical error bars show $\pm2\,\operatorname{MCSE}(q)$,
and the dashed black line denotes ideal calibration,
$\widehat{\operatorname{Cov}}(q)=q$.}
\label{fig:F5}
\end{figure}

Figures~\ref{fig:F5}(a)--(c) show bivariate marginal views
of the repeated-sampling distribution in log-parameter space.
The mean transformed estimates remain reasonably close to
the true transformed parameters, although departures are
more pronounced than for the logistic growth example.
The strong dependence between $\log k_{12}$ and $\log k_{21}$
observed in Figure~\ref{fig:F4}(b) is also evident in
Figure~\ref{fig:F5}(a).

While Figures~\ref{fig:F4}(b)--(d) and
Figures~\ref{fig:F5}(a)--(c) show bivariate marginal
distributions, the coverage calculations in
Figure~\ref{fig:F5}(d) are based on joint three-dimensional
confidence regions, with density thresholds estimated using
Monte Carlo integration with $A=5000$ draws.
At $q=0.95$, empirical coverage is $0.950$, with a Monte Carlo
standard error of $0.0097$.
Empirical coverage tends to fall below the nominal confidence
level as $q$ increases, reaching $0.982$ at $q=0.995$.
These results indicate good calibration at the nominal
$95\%$ level, with some undercoverage at higher nominal levels.

\begin{figure}[htp]
\centering
\includegraphics[width=1.00\textwidth]{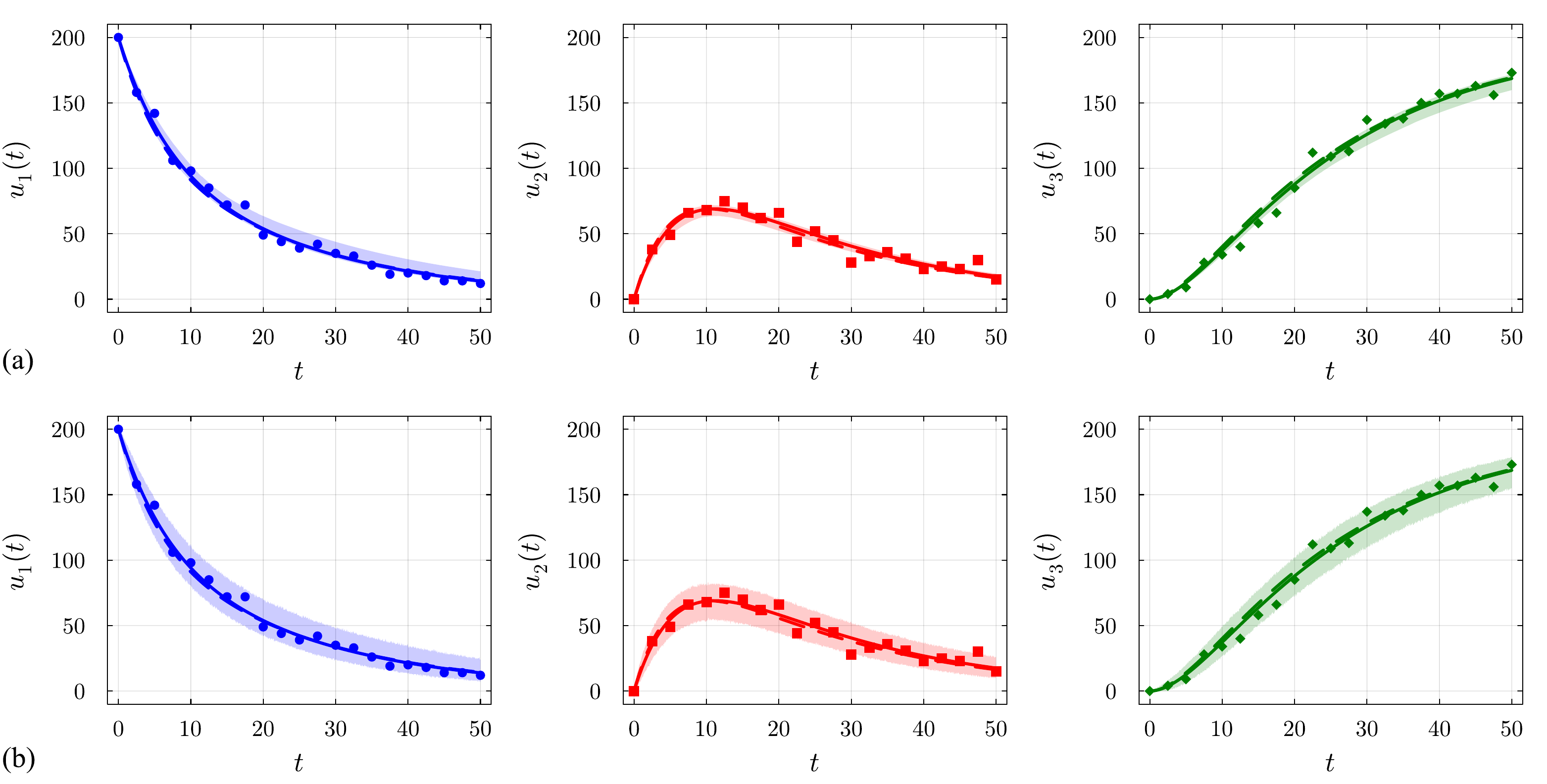}
\caption{Simulation-based uncertainty in model predictions
for the compartment model.
(a)--(c) Pointwise $95\%$ confidence intervals for the
deterministic trajectories $u_1(t)$, $u_2(t)$ and $u_3(t)$,
respectively, constructed by propagating $B=1000$ reflected
parameter samples through the ODE model.
(d)--(f) Pointwise $95\%$ prediction intervals for future
multinomial observations in compartments $U_1$, $U_2$ and $U_3$,
respectively, constructed by simulating multinomial observations
with $N=200$ conditional on each confidence trajectory.
In all panels, symbols denote synthetic observations,
dashed curves denote ODE solutions evaluated at the true
parameters
$\boldsymbol{\theta}_0=(0.10,0.05,0.08)^{\mathsf T}$,
and solid curves denote ODE solutions evaluated at the
estimated parameters
$\widehat{\boldsymbol{\theta}}
=(0.09002,0.03679,0.07739)^{\mathsf T}$.
Shaded regions denote the corresponding confidence and
prediction intervals.}
\label{fig:F6}
\end{figure}

Direct reflection of the compartment trajectories can produce
negative abundances and hence invalid multinomial probabilities.
Instead, we propagate the reflected log-parameter samples,
mapped back to physical parameter space, through the compartment
model as described in Section~\ref{sec:PredictionConfidence}.
The resulting trajectories are non-negative and satisfy the
conservation constraint, giving valid multinomial probabilities
$\mathbf{p}_{\mathrm{conf}}^{*(b)}(t)
=\mathbf{u}_{\mathrm{conf}}^{*(b)}(t)/N$.
Predictive observations are generated according to $\mathbf{Y}_{\mathrm{pred}}^{*(b)}(t)
\sim\operatorname{Multinomial}
(N,\mathbf{p}_{\mathrm{conf}}^{*(b)}(t))$ for $b=1,\ldots,B$.  Despite the strong dependence between $k_{12}$ and $k_{21}$,
the confidence intervals in Figures~\ref{fig:F6}(a)--(c)
remain relatively narrow over the observation period.
This illustrates that substantial parameter uncertainty need
not translate into substantial uncertainty in model predictions.
The wider prediction intervals in Figures~\ref{fig:F6}(d)--(f)
reflect additional multinomial sampling variability.
\newpage 
\subsection{Advection--diffusion PDE model}\label{sec:ADE}

We now extend the simulation-based uncertainty quantification
framework to PDE models using the generalised profiling
methodology developed by Conway and
Simpson~\cite{ConwaySimpson2026}.
We consider the advection--diffusion equation describing
the spatiotemporal evolution of a density $u(x,t)\geq0$,
\begin{equation}
\dfrac{\partial u}{\partial t}
=-\dfrac{\partial}{\partial x}
\left[
vu-D\dfrac{\partial u}{\partial x}
\right],
\label{eq:ADE}
\end{equation}
where $D>0$ is the constant diffusivity and $v\in\mathbb{R}$
is the constant advective velocity.
The advection--diffusion model is widely used to describe
transport and dispersion in environmental
systems~\cite{Zannetti1990,Zheng2002}, as well as the spatio-temporal distribution
of agents in random walk models~\cite{Simpson2025Inference,Plank2025}.
We consider Equation~\eqref{eq:ADE} on $-\infty<x<\infty$
with a Gaussian initial profile,
$u(x,0)=U\exp[-(x/\ell_0)^2]$, where $\ell_0>0$ and $U>0$
specify the characteristic width and height of the initial
profile, respectively.
Although an exact solution is available using Fourier
transforms, it is not required for generalised profiling.

To ensure positivity of the density approximation, we
introduce the log-density $\eta(x,t)=\log u(x,t)$ and
construct a tensor-product spline approximation
$\widetilde{\eta}(x,t)$, so that
$\widetilde{u}(x,t)=\exp(\widetilde{\eta}(x,t))$.
In terms of the log-density, Equation~\eqref{eq:ADE} becomes
\begin{equation}
\frac{\partial\eta}{\partial t}
=D\left[
\frac{\partial^2\eta}{\partial x^2}
+\left(\frac{\partial\eta}{\partial x}\right)^2
\right]
-v\frac{\partial\eta}{\partial x}.
\label{eq:ADE_transformed}
\end{equation}
Although Equation~\eqref{eq:ADE} is linear in $u(x,t)$,
Equation~\eqref{eq:ADE_transformed} is nonlinear in
$\eta(x,t)$.
We calculate the PDE discrepancy using the transformed
equation and tensor-product seven-point Gauss--Legendre
quadrature on each pair of spatial and temporal knot spans.
The nonlinear term is treated iteratively by holding one
factor of $\partial\widetilde{\eta}/\partial x$ fixed during
each least-squares update
(Section~\ref{sec:GPnonlinear}).

\begin{figure}[htpb]
\centering
\includegraphics[width=1.00\textwidth]{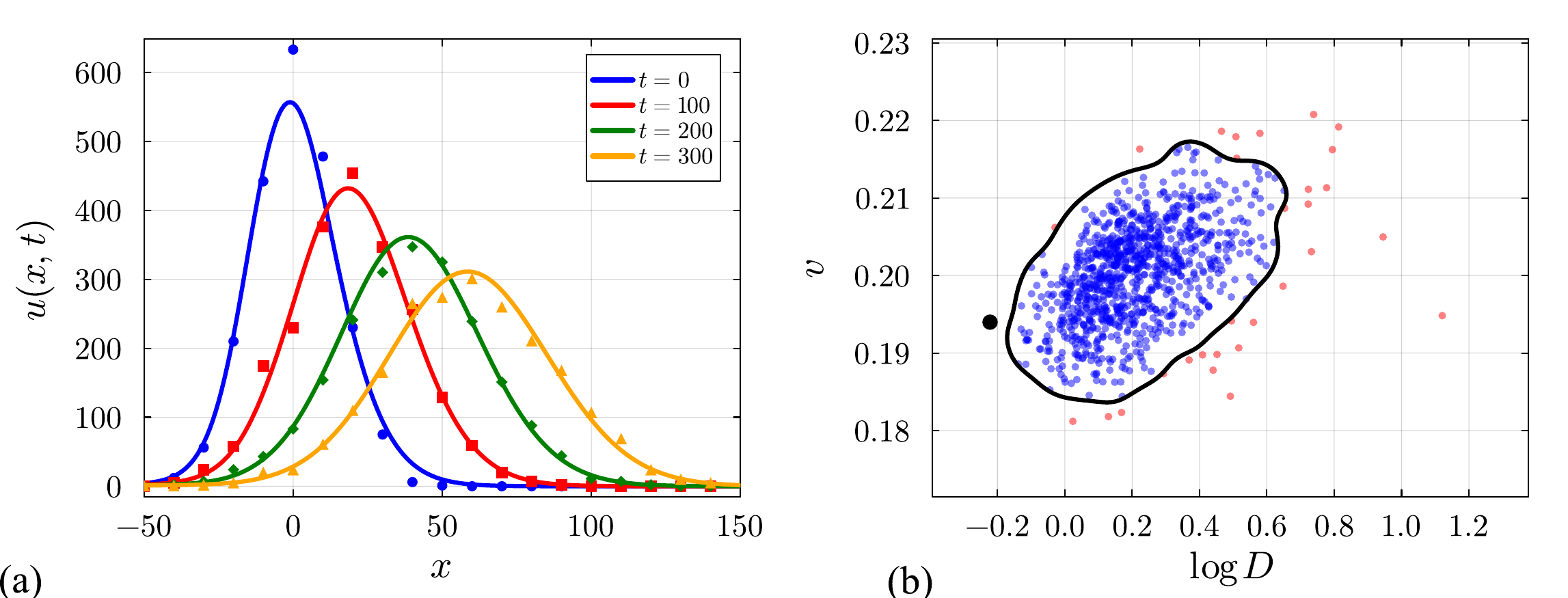}
\caption{Generalised profiling and simulation-based parameter
uncertainty for the advection--diffusion model.
(a) Synthetic Poisson observations generated using
$\boldsymbol{\theta}_0=(1,0.2)^{\mathsf T}$, $U=600$
and $\ell_0=20$, at spatial locations
$x=-50,-40,\ldots,150$ and times $t=0,100,200,300$.
The generalised profiling spline approximations (solid curves)
correspond to
$\widehat{\boldsymbol{\theta}}=(0.8010,0.1940)^{\mathsf T}$.
(b) Reflected bootstrap samples in $(\log D,v)$ parameter
space obtained from $B=1000$ bootstrap replicates.
Blue and red points lie inside and outside the nominal $95\%$
highest-density confidence region, respectively.
The solid black curve denotes the confidence-region boundary,
and the black circle denotes the transformed generalised
profiling estimate.}
\label{fig:F7}
\end{figure}

Motivated by count data arising from random walk models,
we consider independent Poisson
observations~\cite{Simpson2025Inference}.
At spatial locations $x_{k_x}$ and observation times
$t_{k_t}$, we write $Y_{k_xk_t}
\sim\operatorname{Poisson}
\left(u(x_{k_x},t_{k_t})\right)$ for $k_x=1,\ldots,K_x$ and $k_t=1,\ldots,K_t$.  The combination of Poisson observations and the nonlinear
log-density formulation requires IRLS with iterative
linearisation, as described in Section~\ref{sec:GPIRLS}.  Data in Figure~\ref{fig:F7}(a) are generated using the
true parameter vector
$\boldsymbol{\theta}_0=(1,0.2)^{\mathsf T}$, where
$\boldsymbol{\theta}=(D,v)^{\mathsf T}$, with $U=600$
and $\ell_0=20$.
Observations are generated at $K_x=21$ spatial locations,
$x=-50,-40,\ldots,150$, and $K_t=4$ observation times,
$t=0,100,200,300$, giving $K=K_xK_t=84$ observations.

We initialise the spline coefficients using ridge-penalised
Poisson IRLS and use the data discrepancy
$\mathcal{D}_{\mathrm{data}}=-2\ell$ in
Equation~\eqref{eq:deviance}, with
$\mathcal{S}_{\mathrm{d}}=-\ell$ and
$\mathcal{S}_{\mathrm{m}}=\mathcal{D}_{\mathrm{DE}}$
for the adaptive weight updates.
Parameter updates are obtained by linear least squares in
the physical parameters.
IRLS spline updates use a relative convergence tolerance
of $10^{-4}$ and a maximum of 1000 iterations, with
fixed damping to improve numerical convergence.
Unsuccessful fits are repeated using smaller IRLS damping
parameters, and data sets for which successful estimation
cannot be achieved are discarded and replaced.

We construct reflected bootstrap samples in the transformed
parameter space
$\boldsymbol{\psi}=\mathcal{T}(\boldsymbol{\theta})
=(\log D,v)^{\mathsf T}$, which preserves $D>0$ while
leaving the sign of $v$ unconstrained.
The true transformed parameter vector is
$\boldsymbol{\psi}_0=(0,0.2)^{\mathsf T}$.
Generalised profiling gives
$\widehat{\boldsymbol{\theta}}
=(\widehat{D},\widehat{v})^{\mathsf T}
=(0.8010,0.1940)^{\mathsf T}$.
The corresponding spline approximations in
Figure~\ref{fig:F7}(a) reproduce the spatial translation and
spreading of the density profile despite the heteroscedastic
variability associated with the Poisson observations.

Figure~\ref{fig:F7}(b) shows the reflected bootstrap samples
and corresponding nominal $95\%$ joint confidence region in
$(\log D,v)$ parameter space, constructed using grid-based
KDE integration.
The bounded confidence region indicates that the data provide
information about both parameters, while its orientation
reveals dependence between the parameter estimates.
Unlike the examples in
Sections~\ref{sec:Logistic}--\ref{sec:Compartment}, the
generalised profiling estimate lies away from the centre of
the reflected bootstrap distribution, particularly in the
$\log D$ direction, suggesting finite-sample estimation bias.

\begin{figure}[htpb]
\centering
\includegraphics[width=1.00\textwidth]{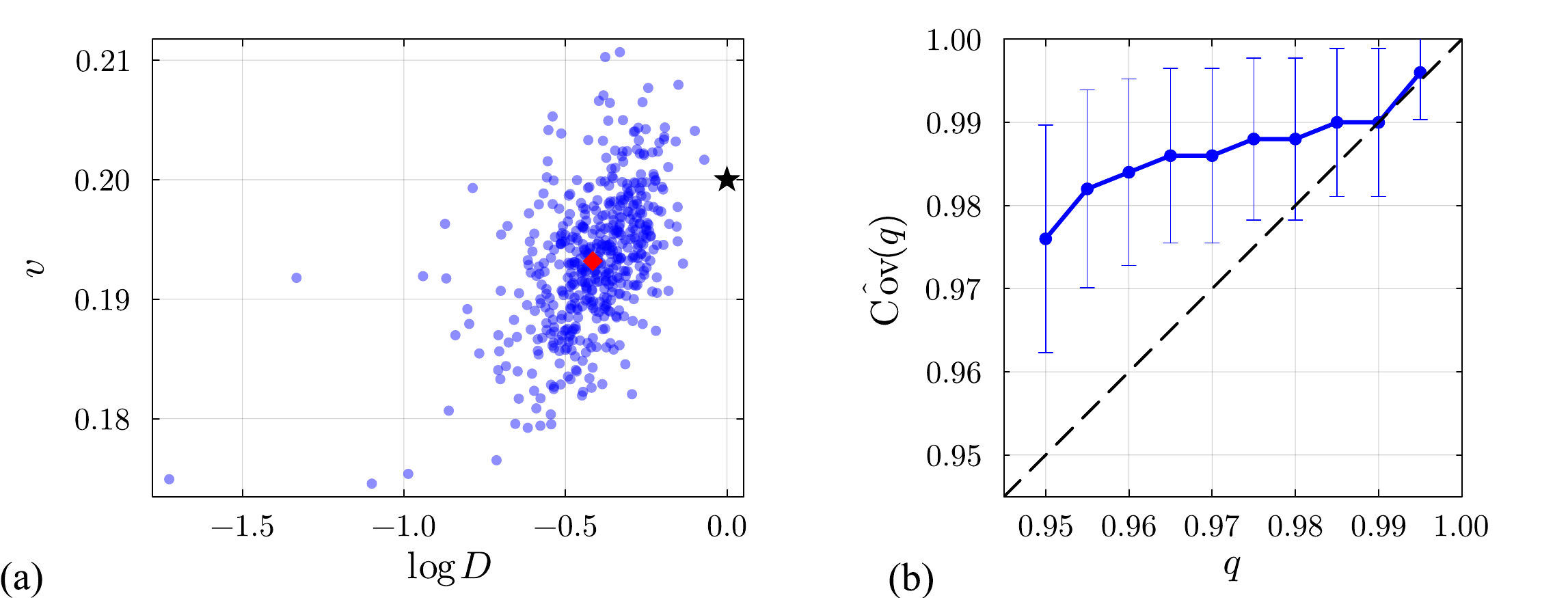}
\caption{Repeated-simulation assessment of parameter estimation
and confidence-region calibration for the advection--diffusion
model.
(a) Sampling distribution of the generalised profiling
estimates $(\log\widehat{D},\widehat{v})^{\mathsf T}$ obtained
from $M=500$ successfully completed outer simulations using
$\boldsymbol{\theta}_0=(1,0.2)^{\mathsf T}$.
Blue points denote individual estimates, the black star
denotes the true transformed parameter vector
$\boldsymbol{\psi}_0=(0,0.2)^{\mathsf T}$, and the red
diamond denotes the mean transformed parameter estimate.
(b) Empirical coverage probability
$\widehat{\operatorname{Cov}}(q)$ of the joint confidence
regions in transformed parameter space as a function of the
nominal confidence level $q$.
Each outer simulation uses $B=1000$ bootstrap replicates.
Vertical error bars show $\pm2\,\operatorname{MCSE}(q)$,
and the dashed black line denotes ideal calibration,
$\widehat{\operatorname{Cov}}(q)=q$.}
\label{fig:F8}
\end{figure}

The repeated-sampling distribution in Figure~\ref{fig:F8}(a)
confirms appreciable finite-sample bias, particularly for $D$.
The mean estimates on the original parameter scale are
$(0.6673,0.1932)^{\mathsf T}$, compared with the true
parameter vector $\boldsymbol{\theta}_0=(1,0.2)^{\mathsf T}$.
For the coverage calculations, density thresholds are
estimated using Monte Carlo integration with $A=20\,000$ draws.
Despite the estimation bias, empirical coverage at $q=0.95$
is $0.976$, with a Monte Carlo standard error of $0.0068$,
indicating overcoverage.
This behaviour is consistent with the greater dispersion
of the bootstrap distribution relative to the repeated-sampling
distribution: the mean bootstrap standard deviations are
approximately $12\%$ and $9\%$ larger for $\log D$ and $v$,
respectively.

Of the $500\,000$ retained inner bootstrap estimates,
$2.9\%$ require reduced IRLS step sizes, and just one outer data
set was discarded to give $M=500$ successful outer
simulations. The coverage estimates are therefore conditional on successful
completion of the estimation and bootstrap procedures.
Nevertheless, despite appreciable estimation bias, the
transformed-space confidence regions show no evidence of
undercoverage over the range of nominal confidence levels
considered.

\begin{figure}[htpb]
\centering
\includegraphics[width=1.00\textwidth]{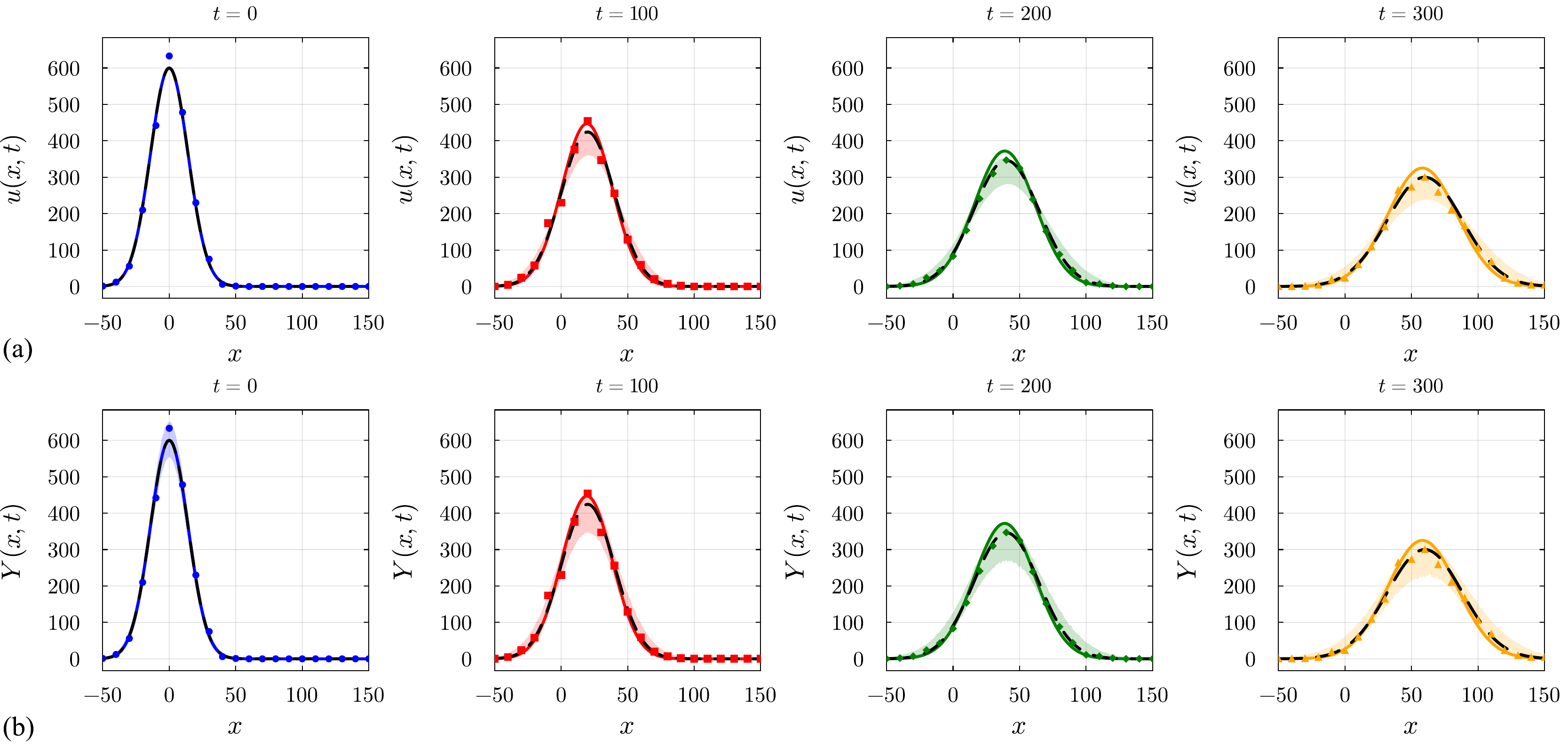}
\caption{Simulation-based uncertainty in model predictions
for the advection--diffusion model.
The four columns correspond to $t=0,100,200,300$.
(a) Pointwise $95\%$ confidence intervals for the deterministic
density $u(x,t)$, constructed by propagating $B=1000$ reflected
parameter samples through the PDE model.
(b) Pointwise $95\%$ prediction intervals for future Poisson
observations, constructed by simulating Poisson observations
conditional on each confidence trajectory.
In all panels, symbols denote synthetic observations,
dashed curves denote PDE solutions evaluated at the true
parameters $\boldsymbol{\theta}_0=(1,0.2)^{\mathsf T}$,
and solid curves denote PDE solutions evaluated at the
estimated parameters
$\widehat{\boldsymbol{\theta}}=(0.8010,0.1940)^{\mathsf T}$.
Shaded regions denote the corresponding confidence and
prediction intervals.}
\label{fig:F9}
\end{figure}

Figure~\ref{fig:F9}(a) shows pointwise $95\%$ confidence
intervals for the deterministic density obtained by propagating
the reflected parameter samples through the original PDE model.
Since the initial condition is fixed and independent of $D$
and $v$, there is no parameter-induced uncertainty at $t=0$.
At later times, uncertainty in diffusivity and advective
velocity affects the spreading and translation of the density
profile.
Predictive observations are generated according to
\begin{equation}
Y_{\mathrm{pred}}^{*(b)}(x,t)
\sim\operatorname{Poisson}
\left(u_{\mathrm{conf}}^{*(b)}(x,t)\right),
\qquad b=1,\ldots,B.
\end{equation}
Propagation of the reflected parameter samples through
Equation~\eqref{eq:ADE} ensures non-negative densities and
hence valid Poisson intensities.
The wider prediction intervals in Figure~\ref{fig:F9}(b)
reflect additional observation variability, which is greatest
where the expected counts are large.

\section{Conclusions and Future Work}\label{sec:conclusions}

Generalised profiling provides an efficient approach for parameter
estimation in DE models by replacing repeated numerical solution of
the governing DE with a spline approximation. Previous work has
developed methods for quantifying parameter uncertainty within
generalised profiling, particularly through local derivative-based
approximations to the sampling variability of parameter estimates,
with much of this development focused on additive Gaussian
observation models. While these methods provide computationally
efficient local descriptions of uncertainty, they do not directly
characterise departures from the local approximation or establish
whether nominal confidence sets achieve their intended finite-sample
coverage. Furthermore, uncertainty quantification for non-Gaussian
observation processes has received comparatively little attention
within the generalised profiling framework.

In this work, we develop a complementary simulation-based approach
that treats the complete generalised profiling procedure as a
computational estimator whose finite-sample behaviour is
characterised through repeated simulation. By generating synthetic
observations from the fitted DE and observation models and
reapplying the complete estimation procedure, the framework
accommodates nonlinear parameter dependence and non-Gaussian
sampling distributions without relying on a local covariance
approximation. Reflected parametric bootstrap samples are used to
construct marginal and joint parameter confidence sets, while
nested simulation experiments provide a direct assessment of
their frequentist coverage and calibration. Parameter uncertainty
is propagated through the original DE model to construct confidence
intervals for deterministic trajectories and prediction intervals
for future observations. Reflection in transformed parameter
space provides a means of respecting physical parameter constraints
when constructing these intervals. The computational efficiency
of generalised profiling is particularly important in this context,
given the large number of parameter estimation problems that must
be solved during bootstrapping and coverage assessment.

The three case studies demonstrate the applicability of the
framework to linear and nonlinear ODE and PDE models with Gaussian,
multinomial and Poisson observations. They also reveal important
distinctions between practical identifiability, estimator bias,
confidence-region calibration and predictive uncertainty.
The logistic growth example demonstrates approximately nominal
finite-sample coverage for a well-identified model with little
estimation bias. The compartment model illustrates that strong
dependence between parameter estimates need not translate into
substantial uncertainty in model predictions. The advection--diffusion
example demonstrates that useful parameter confidence regions can
be constructed despite appreciable finite-sample estimation bias,
although the resulting confidence regions are somewhat conservative
at the nominal $95\%$ confidence level. Together, these results
highlight the importance of examining the sampling behaviour of
the estimator and assessing confidence-region calibration, rather
than relying solely on point estimates or the quality of the fitted
spline approximations.

There are several natural directions for future work. While our
simulation experiments assess the frequentist coverage of joint
parameter confidence regions, the repeated-sampling coverage of
the pointwise confidence and prediction intervals remains to be
investigated. The framework could also be extended to more complex
process and observation models, including larger systems of DEs,
partially observed systems, and observation processes exhibiting
overdispersion or correlation. Other methodological extensions
include investigating alternative basis-function representations
and developing computational strategies to reduce the cost of
the nested bootstrap calculations required for large-scale models.

Applying the workflow to structurally non-identifiable models
would also be informative~\cite{Frohlich2014,SimpsonMaclaren2024,
Simpson2025}, particularly for distinguishing structural
non-identifiability from weak practical identifiability arising
from finite and noisy data. A related direction is to combine
generalised profiling with model reduction by starting with a
complex model and investigating how far the model can be simplified
while retaining practically identifiable parameters and adequate
predictive performance~\cite{Cole2010,Cole2020,Meshkat2011}.
This naturally connects with model selection, where simulation-based
uncertainty quantification could be used alongside predictive
criteria to compare competing mechanistic descriptions.
Further opportunities include experimental design, for example
identifying observation times or measurement types that most
effectively reduce parameter uncertainty. These extensions would
help establish generalised profiling as a broader computational
framework for inference, model assessment, experimental design
and prediction in DE models.

\noindent
\textit{Acknowledgments}: Computational resources  were provided by the eResearch Office at QUT, Brisbane, Australia.  We appreciate support from the Australian Research Council (CE230100001).

\noindent
\textit{AI Disclosure}: Generative AI tools (ChatGPT and Copilot) were used to assist with algorithm and software development, and manuscript refinement. All results, interpretations, and conclusions were independently verified by the authors, who take full responsibility for the manuscript and software.

\noindent
\textit{Data Availability}: Open-source Julia code to replicate all calculations is provided on \href{https://github.com/ProfMJSimpson/GP_Bootstrap}{GitHub}.

\printbibliography

\end{document}